\documentclass[12pts,
aps,
floatfix,
letterpaper,
prx,
longbibliography,
singlecolumn,
reprint,
superscriptaddress]{revtex4-2}
\usepackage[up,bf,raggedright]{titlesec}

\usepackage[sectionbib]{bibunits}

\AtBeginDocument{
  \renewcommand{\selectlanguage}[1]{}
}
\usepackage{newtxtext,newtxmath}

\usepackage[colorlinks=true, linkcolor=blue]{hyperref}

\hypersetup{citecolor=blue, linkcolor=blue, urlcolor=blue}

\usepackage{lipsum}
\usepackage{graphicx} 
\usepackage{amsfonts}
\usepackage{amsmath}
\usepackage{braket}
\usepackage{gensymb}
\usepackage{hyperref}
\usepackage{dsfont}
\usepackage{booktabs}
\usepackage[capitalize]{cleveref}

\usepackage[utf8]{inputenc}

\date{\today}

\begin{document}

\title{Signatures of vortex dynamics in Bi$_2$Sr$_2$CaCu$_2$O$_{8+x}$ revealed by multimodal quantum sensing}
\author{Kai-Hung Cheng} 
\thanks{These authors contributed equally to this work.}
\affiliation{Department of Electrical and Computer Engineering, Princeton University, Princeton, NJ 08544, USA}

\author{Zeeshawn Kazi} 
\thanks{These authors contributed equally to this work.}
\affiliation{Department of Electrical and Computer Engineering, Princeton University, Princeton, NJ 08544, USA}

\author{Rhine Samajdar} 
\affiliation{Department of Electrical and Computer Engineering, Princeton University, Princeton, NJ 08544, USA}

\author{Yifan F. Zhang} 
\affiliation{Department of Electrical and Computer Engineering, Princeton University, Princeton, NJ 08544, USA}

\author{Hideyuki Watanabe}
\affiliation{National Institute of Advanced Industrial Science and Technology (AIST), Tsukuba Central 2, 1-1-1, Umezono, Tsukuba, Ibaraki 305-8568, Japan}

\author{Genda Gu}
\affiliation{Condensed Matter Physics and Materials Science Division, Brookhaven National Laboratory, Upton, NY, USA}

\author{David A. Huse} 
\affiliation{Department of Physics, Princeton University, Princeton, NJ 08544, USA}

\author{Sarang Gopalakrishnan} 
\affiliation{Department of Electrical and Computer Engineering, Princeton University, Princeton, NJ 08544, USA}

\author{Philip Kim} 
\affiliation{John A. Paulson School of Engineering and Applied Sciences, Harvard University, Cambridge, MA, USA}
\affiliation{Department of Physics, Harvard University, Cambridge, MA, USA}

\author{Nathalie P.\ de Leon}
\thanks{Corresponding author. Email: npdeleon@princeton.edu}
\affiliation{Department of Electrical and Computer Engineering, Princeton University, Princeton, NJ 08544, USA}

\maketitle
\onecolumngrid

Cuprate superconductors exhibit high superconducting critical temperatures and rich phase diagrams, which have motivated intensive study since their discovery~\cite{bednorz_possible_1986,maeda_new_1988, damascelli_angle-resolved_2003, keimer_quantum_2015, blatter_vortices_1994,fisher_thermal_1991, anderson_hard_1964}. Despite this long history, a full picture of the nature of superconductivity in these systems remains elusive. In particular, the dynamics in cuprates comprise multiple coexisting physical phenomena that contribute overlapping observational signatures~\cite{zeldov_thermodynamic_1995, cubitt_direct_1993, reyes_vortex_1997, oral_direct_1998, yeshurun_magnetic_1996, palstra_dissipative_1990, vishik_photoemission_2018}. In this work, we perform spatially resolved, multimodal measurements of Bi$_2$Sr$_2$CaCu$_2$O$_{8+x}$ (BSCCO) using ensembles of nitrogen vacancy centers in diamond, leveraging a combination of static magnetic field sensing and magnetic noise spectroscopy with wide-field imaging to disentangle distinct dynamical phenomena in the superconducting state~\cite{casola_probing_2018, rovny_nanoscale_2024}. We directly image superconducting vortices and observe temperature-dependent vortex lattice order and creep~\cite{anderson_hard_1964, abrikosov_magnetic_1957}. Noise spectroscopy at several applied magnetic fields reveals temperature-dependent signatures in both the MHz and GHz bands, which we describe using models of thermally activated flux hopping and viscous jitter of vortices. In addition, near the critical temperature, we observe spatially delocalized magnetic noise that can be ascribed to supercurrent fluctuations. Our work demonstrates the power of multimodal magnetometry with high spatial resolution to illuminate complex superconducting dynamics in cuprates with quantitative multiparameter estimation. This framework can be immediately applied to probing other phases in BSCCO~\cite{damascelli_angle-resolved_2003, keimer_quantum_2015, vishik_photoemission_2018}, and will find broad applications in studying a variety of quantum materials~\cite{casola_probing_2018, rovny_nanoscale_2024}. 

\section{I. Introduction}
The high-temperature cuprate superconductor family has attracted wide attention in material science and condensed matter physics research since its discovery in the late 1980s \cite{bednorz_possible_1986,wu_superconductivity_1987,maeda_new_1988, damascelli_angle-resolved_2003, keimer_quantum_2015, vishik_photoemission_2018}. The cuprates exhibit not only high critical temperature ($T_c$), but also a rich phase diagram within the mixed phase of a type-II superconductor due to thermal fluctuations, material disorder, and interactions between superconducting vortices \cite{blatter_vortices_1994,fisher_thermal_1991, anderson_hard_1964}. Previous studies have applied various methods targeting the physics of superconducting vortices in cuprates, studying phenomena such as vortex lattice melting \cite{zeldov_thermodynamic_1995, cubitt_direct_1993, reyes_vortex_1997, oral_direct_1998} and flux creep \cite{yeshurun_magnetic_1996, palstra_dissipative_1990}. Despite a long history of extensive study, a comprehensive picture of dynamics in cuprates is still elusive, motivating further study with novel probes.

Nitrogen vacancy (NV) centers in diamond offer multiple sensing modes in one tool, including DC magnetometry and magnetic noise spectroscopy with sub-micrometer spatial resolution~\cite{casola_probing_2018, rovny_nanoscale_2024}. Furthermore, NV centers can be used to probe nonlocal magnetic field correlations, enabling the measurement of two-point magnetic field correlators~\cite{rovny_nanoscale_2022, cheng_massively_2025, cambria_scalable_2025, le_wideband_2025} and momentum-resolved power spectral density \cite{kazi_momentum-resolved_2026}. 
The broad applicability of NV center magnetometry enables study of a variety of material systems~\cite{casola_probing_2018, rovny_nanoscale_2024}, in particular, superconductors~\cite{thiel_quantitative_2016, bhattacharyya_imaging_2024}.
Noise spectroscopy with NV centers has been used to study electron~\cite{kolkowitz_probing_2015, andersen_electron-phonon_2019} and spin transport~\cite{xue_magnon_2026}. In particular, a recent study of Bi$_2$Sr$_2$CaCu$_2$O$_{8+x}$ (BSCCO) reported noise associated with quasiparticle excitations and vortices~\cite{liu_quantum_2025}.

In this work, we fully exploit the multimodal capabilities of NV sensing to study superconducting vortex dynamics in optimally doped BSCCO [\cref{fig:vortex_img}\textbf{a}]. We quantitatively image hundreds of superconducting vortices simultaneously and analyze their temperature-dependent lattice ordering and reorganization. Combining static field and magnetic noise measurements, we identify the vortex solid/glass phase and the vortex liquid phase. In the vortex solid/glass phase, we observe a complex temperature dependence of the magnetic noise in the MHz and GHz bands, revealing two distinct mechanisms of thermally activated flux motion. Finally, we combine static field and magnetic noise maps to deconvolve a delocalized noise channel arising from supercurrent fluctuations. 
This multimodal experimental framework provides a new way to disambiguate between competing theoretical models of dynamics in superconductors~\cite{zhang_detecting_2026, cheng_qubit_2026, romare_probing_2026}.

\section{II. Quantitative magnetic field imaging of superconducting vortices}
Our experimental platform leverages wide-field magnetometry using dense, near-surface NV center ensembles to study magnetic properties of BSCCO. We directly exfoliate BSCCO flakes ($\sim$500~nm thick) onto a diamond hosting NV centers at a depth of approximately 120~nm from the surface and image the NV center fluorescence using a low-noise camera~[\cref{fig:vortex_img}\textbf{a}]~\cite[Methods \cref{exptdetails,sec:methods_integration} and Extended Data \cref{fig:SI_direct_exfoliation}]{noauthor_see_nodate}. At different sample temperatures, we map the magnetic field using wide-field optically detected magnetic resonance (ODMR)~\cite[Methods \cref{sec:methods_expt_details} and Extended Data \cref{fig:SI_pulse_sequence}]{noauthor_see_nodate}. As we cool the sample below its superconducting transition temperature ($T_c=86.4$~K, the midpoint of Meissner screening~\cite[Methods \cref{sec:methods_temperatures}]{noauthor_see_nodate}) with an applied magnetic field, we observe a static magnetic field structure that consists of individual, point-like features and line defects~[\cref{fig:vortex_img}\textbf{c}~(top)] that are not present in the fluorescence map~[\cref{fig:vortex_img}\textbf{b}]. When the sample is cooled down with no extra applied field, the number of point-like features is significantly reduced~[\cref{fig:vortex_img}\textbf{c}~(bottom)]. To understand their origin, we compare the average spacing of the point-like features at different applied magnetic fields to the expected Abrikosov vortex lattice constant~\cite{abrikosov_magnetic_1957} and find quantitative agreement~[\cref{fig:vortex_img}\textbf{d}]. 
Additionally, we measure the magnetic flux associated with each feature by segmenting the magnetic field map into its Voronoi diagram~[\cref{fig:vortex_img}\textbf{e}, inset] and computing the associated magnetic flux within each cell. We then plot the cumulative magnetic flux; the slope (20.68(3) G$\cdot$µm$^2$) gives the average flux per region, which quantitatively agrees with the value of the magnetic flux quantum $\Phi_0=\frac{h}{2e}$. These experiments unambiguously identify these point-like magnetic features as superconducting vortices~[\cref{fig:vortex_img}\textbf{e}]. 

\section{III. Temperature-dependent vortex ordering and reorganization}
Equipped with the ability to quantitatively image superconducting vortices in BSCCO, we analyze their positions to study their ordering~[\cref{fig:vortex_analysis}\textbf{a}].
In this experiment, we first cool the sample to 20~K without an applied field (zero-field cooling, ZFC), introduce the field, and then measure the static field map every 5~K while warming up. For the field-cooled (FC) condition, we warm the sample above $T_c$, and then measure the field map as the sample cools down in the externally applied field. From each vortex map we compute the corresponding static structure factor [\cref{fig:vortex_analysis}\textbf{a}]. Under ZFC, no order is visible in the structure factor at low temperature. As temperature rises, flux enters the sample and is pinned at random sites [\cref{fig:vortex_analysis}\textbf{a}]. The corresponding structure factor in this regime shows a ring, indicating no orientational order. The ring diameter grows with temperature as more vortices enter and saturates at $\sim$50-60~K. Peaks with sixfold symmetry appear above $\sim$60~K, and this symmetry is also present in the FC condition. As the sample is cooled from high temperature in an applied field, the vortex lattice becomes disordered, but the sharpness of the ring in the structure factor persists to lower temperatures than in the ZFC case.

We quantify the ordering of the vortex lattice with the pair-correlation function, $g(r)$, and the orientational correlation function, $g_6(r)$~\cite[Methods \cref{si:corr_functions}]{noauthor_see_nodate}. The left column of \cref{fig:vortex_analysis}\textbf{b} shows the height of the first peak of $g_6(r)$ (top) and $g(r)$ (bottom), corresponding to the correlation of two points separated by one lattice spacing. The right column shows the rotational and translational correlation lengths $\xi_6$ and $\xi_T$~\cite[Methods \cref{si:corr_functions} and Extended Data \cref{fig:SI_vortex_order}]{noauthor_see_nodate}. $\xi_6$ and both heights of the first peak  decrease with decreasing temperature, while $\xi_T$ stays at about one lattice spacing. This indicates that the orientational domains shrink on cooling, and positional order is short range throughout. The thermal activation of vortex lattice ordering suggests that the vortices are pinned at low temperatures and the lattice structure is dominated by the intrinsic disorder of the material. As the temperature increases, the vortices gain enough thermal energy to overcome pinning and form an ordered structure that is determined by the vortex-vortex interaction.

To directly observe thermal activation of vortex motion, we image the time-resolved magnetic field map with a temporal resolution around $\Delta t\approx30$\;minutes. \cref{fig:vortex_analysis}\textbf{c} shows the difference between two magnetic field images that are separated in time by $\Delta t$, at both 15\;K (bottom) and 65\;K (top). The bright regions in the difference map at 65\;K indicate where the vortices have moved between consecutive frames; on the other hand, the difference map at 15\;K is featureless, suggesting that the timescale for vortex creep depends strongly on temperature~\cite{blatter_vortices_1994}.

\section{IV. Noise associated with flux motion}
We now turn to noise spectroscopy to study the temperature-dependent dynamics of superconducting vortices~\cite{anderson_hard_1964, blatter_vortices_1994, zhang_detecting_2026, cheng_qubit_2026}~[\cref{fig:vortex_noise}\textbf{a}]. 
We measure the NV center depolarization rate $\Gamma_1 \equiv 1/T_1$ and the decoherence rate $\Gamma_2 \equiv 1/T_2$, which measure magnetic noise in the GHz and MHz bands, respectively. We measure these rates as a function of position at 60~K, and observe a spatial dependence in both noise channels [\cref{fig:vortex_noise}\textbf{b}, $B_{\text{applied}}=15$~G].
The sixfold symmetry in the autocorrelation maps [\cref{fig:vortex_noise}\textbf{b}, inset] suggests that the vortices spatially modulate the amplitude of magnetic noise. 

As we measure the magnetic noise averaged over the wide-field image across a broad temperature range~[\cref{fig:vortex_noise}\textbf{c}, $B_{\text{applied}}=40$~G, field-cooled], we observe that the noise first increases with temperature and then falls in both channels. For $\Gamma_2$, the noise peaks around 50\;K, while the noise peaks around 88~K for $\Gamma_1$. In addition to the peak around 50~K, $\Gamma_2$ shows an additional sharp cutoff around 83\;K, while the peak in $\Gamma_1$ has a broad shoulder extending to lower temperatures. We measure $\Gamma_1$ and $\Gamma_2$ at several applied fields, up to 129~G. With increasing field, the noise cutoff temperature of $\Gamma_2$ decreases~[\cref{fig:vortex_noise}\textbf{d}, inset], and the shoulder in $\Gamma_1$ grows.

This temperature dependence is reminiscent of the thermally activated ordering of the vortex lattice in \cref{fig:vortex_analysis}, suggesting that the noise may arise from vortex motion. Prior theoretical predictions suggest that superconducting vortices can hop between pinning sites, producing magnetic fluctuations~\cite{anderson_theory_1962, anderson_hard_1964}, which has been measured in BSCCO with a bandwidth less than 100~Hz \cite{ferrari_distribution_1990, lee_correlation_1995}. Following this idea, we model the noise as random flux hopping between neighboring pinning sites, where the hopping rate is given by an Arrhenius activation~\cite{anderson_theory_1962}, 
\begin{equation}\Gamma_{\text{hop}}=\Gamma_0\exp\left(\frac{-U(B,T)}{k_BT}\right),
\end{equation}
where $\Gamma_0$ is an attempt frequency. $U(B,T)$ is the effective pinning potential energy and is given by pinning sites in the material and interactions between vortices, which softens when approaching $T_c$~\cite[Methods \cref{sec:methods_hop_model} and Extended Data \cref{fig:SI_energy_landscape}]{noauthor_see_nodate}.
The interacting vortex hopping model produces a Lorentzian noise spectrum with corner frequency given by $\Gamma_{\text{hop}}$ and is consistent with the observed temperature dependence of the noise [\cref{fig:vortex_noise}\textbf{c}, dashed curves]: the corner frequency of the noise spectrum changes exponentially with temperature, moving the noise spectrum from the MHz band at lower temperatures into the GHz band at higher temperatures. 
The Lorentzian noise spectrum also obeys a sum rule, meaning that as the corner frequency increases, the peak intensity decreases, giving the change in noise amplitude between the MHz and GHz bands by about 3 orders of magnitude. This model explains how a single mechanism manifests as a temperature-dependent noise spectrum, which produces features in different frequency bands at different temperatures. 

However, the vortex hopping model does not predict the observed shoulder and abrupt cutoff in $\Gamma_2$. Following~\cite{zeldov_thermodynamic_1995}, we fit the cutoff temperature to the reported solid-to-liquid transition as a function of applied field, and we find good agreement to the data~[\cref{fig:vortex_noise}\textbf{d}, inset]. Moreover, we observe a sharp disappearance of the static vortex pattern at the cutoff temperature \cite[Extended Data \cref{fig:SI_static_melting_signature}]{noauthor_see_nodate}, as has also been previously observed with scanning-Hall measurements~\cite{oral_direct_1998}. From these observations, we conclude that the MHz band noise is associated with the vortex solid/glass phase. Previous work measured a sharp increase in kHz-band noise below the vortex lattice melting temperature in a cuprate superconductor~\cite{bachman_high-field_1998}, suggesting a Lorentzian noise spectrum resulting from an overdamped system below the melting temperature.

Therefore, we model this extra noise as damped vortex motion under the same vortex-vortex interaction potential used in the previous model~\cite{bardeen_theory_1965}. In contrast to discrete hopping, this viscous jitter model represents the smooth motion of vortices perturbed by thermal energy, in the presence of drag, with the vortex-vortex interaction acting as a restoring force in the vortex solid/glass phase. 
The damped vortex motion has a decay rate of:
\begin{equation}
    \Gamma_c = \frac{k}{\eta},
\end{equation}
where $k$ is the average spring constant and $\eta$ is the drag \cite{gittleman_radio-frequency_1966,coffey_unified_1991, bardeen_theory_1965}, \cite[Methods \cref{sec:methods_vj_model}]{noauthor_see_nodate}. This model produces a Lorentzian noise spectrum with corner frequency at $\Gamma_c$ that scales with increasing field, and the noise amplitude decreases by the sum rule. On the other hand, the noise amplitude grows with rising temperature since the vortex motion is thermally driven [\cref{fig:vortex_noise}\textbf{b}]. The model predicts corner frequencies in the range of 10s of MHz, and falls significantly at the several GHz range, consistent with its weak presence in the $\Gamma_1$ measurement. 

The combined models provide an excellent fit for the temperature and field dependence of $\Gamma_1$ and $\Gamma_2$ away from $T_c$. After subtracting the contribution of noise associated with the two models described above, we observe a residual in $\Gamma_1$ closer to $T_c$, which we investigate in the following section.

\section{V. Noise associated with supercurrent fluctuations near $T_c$}

\begin{figure*}[ht]
	\centering
	\includegraphics[width=136mm]{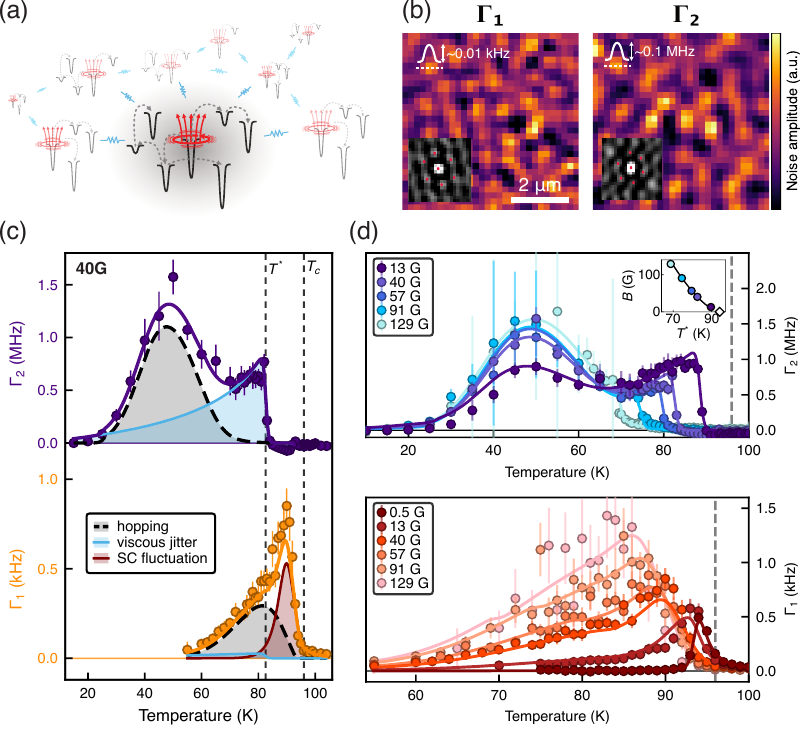}
	\caption{\textbf{Flux motion in BSCCO produces temperature dependent magnetic noise in the MHz and GHz bands}. 
    \textbf{a}, Random hopping of superconducting vortices between pinning sites and damped jitter of vortices are sources of magnetic noise.
    \textbf{b}, Spatially resolved magnetic noise maps measured using NV centers in both $\Gamma_1$ (left) and $\Gamma_2$ (right). The insets of both panels indicate the respective autocorrelation map of the magnetic noise maps, where sixfold symmetry is observed. The red dots in the inset are guide to the eyes. Both datasets are taken at 60~K with FC in 15~G. 
    \textbf{c}, Wide-field NV center spin decoherence ($\Gamma_2$, MHz frequency band) and relaxation ($\Gamma_1$, GHz frequency band) rates measured from 15\;K to 90\;K with 40\;G magnetic field applied perpendicular to the BSCCO sample plane. The data presented here is the background-subtracted rate, where we subtract the off-BSCCO rate from the on-BSCCO rate to extract the contribution from the material. $T^*$: vortex solid-to-liquid transition temperature.
    \textbf{d}, The NV center spin decoherence (top) and relaxation (bottom) rate as a function of temperature measured at different applied magnetic fields under BSCCO. The lines in both panels are joint fits to the models. The dashed vertical lines are at $T_c$. Inset (top): $\Gamma_2$ cutoff temperatures at different applied magnetic fields. The line is the fit to the vortex solid-to-liquid transition line presented in~\cite{zeldov_thermodynamic_1995}, with $T^*=T_{m0}[1-(B/B_0)^{1/\alpha}]$ and fitted $T_{m0}=94.06\pm0.18$\;K, $B_0=1.04\pm0.02$\;kG, and $\alpha=1.55$ being a fixed constant.
    Note: All curves (dashed and solid) in \textbf{c} and \textbf{d} come from a joint fit of the flux hopping, viscous jitter and thermally excited supercurrent fluctuation models to all temperature and field dependent data simultaneously~\cite[Methods \cref{sec:SI_joint_fit}]{noauthor_see_nodate}. $T_c=95.4$~K for this sample.
    }
	\label{fig:vortex_noise}
\end{figure*}

\begin{figure*}[ht]
	\centering
	\includegraphics[width=180mm]{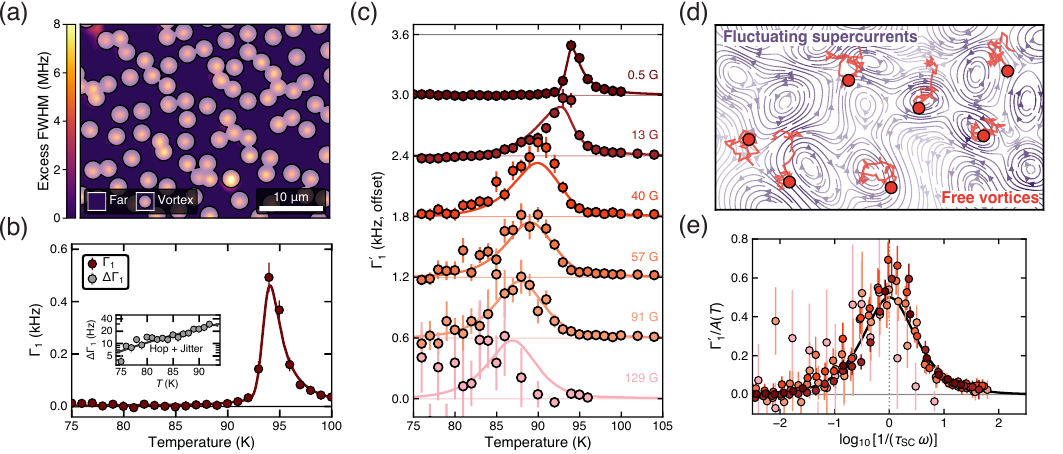}
	\caption{\textbf{Signature of supercurrent fluctuations near $T_c$}. 
    \textbf{a}, In the absence of applied field, wide-field ODMR at 70\;K reveals sparse superconducting vortices whose density is consistent with the Earth's magnetic field. Mapping the average excess full-width-half-maximum (FWHM) linewidth lets us determine regimes near vortices (vortex) and away from vortices (far).
    \textbf{b}, Combining spatially resolved magnetic field and magnetic noise imaging enables extraction of the magnetic noise localized to vortices and far from vortices. The excess noise localized to vortices $\Delta\Gamma_1$ (gray) is consistent with a fit to the flux creep model (inset). The sharp peak in magnetic noise near the critical transition is spatially delocalized and is even present far away from field-induced vortices. 
    \textbf{c}, Magnetic noise in the GHz band after subtracting the contribution from vortex creep and viscous jitter ($\Gamma_1'\equiv\Gamma_1-(\Gamma_1^{\text{hop}}+\Gamma_1^{\text{jitter}})$). Different applied field conditions are offset by 0.6 kHz. Lines are fits to the supercurrent fluctuation model.
    \textbf{d}, Fluctuating supercurrents decay when a free vortex crosses their path, producing magnetic noise. 
    \textbf{e}, The reduced $\Gamma_1$ traces are normalized by their fitted amplitudes  $A(T)$ and plotted with the temperature axis rescaled to the normalized supercurrent decay rate $y=1/(\tau_{\text{SC}}\omega)$. Colors correspond to different applied fields and the black line is $y/(1+y^2)$.
    $T_c=95.4$~K for this sample.
    }
\label{fig:sc_fluctuation}
\end{figure*}

So far, we have investigated two magnetic noise signatures directly related to the random motion of superconducting vortices. However, near the critical transition, there exists a peak in $\Gamma_1$ that is not explained by the flux hopping or viscous jitter models~[\cref{fig:vortex_noise}\textbf{b}]. To quantitatively interrogate whether this is a distinct noise channel, we investigate this noise feature using the combination of high-resolution static field and magnetic noise imaging. Without an applied field, we image a low superconducting vortex density consistent with a $\sim$0.5~G residual field~[\cref{fig:sc_fluctuation}\textbf{a}]. Spatial mapping allows us to identify and separate regions near these non-interacting, field-induced vortices (within 0.5~µm) and far away from vortices (greater than 1.6~µm), and compare the magnetic noise in the ``vortex" and ``far" regions~[\cref{fig:sc_fluctuation}\textbf{b}]. The excess noise localized to vortices ($\Delta\Gamma_1 \equiv \Gamma_1^{\text{vortex}} - \Gamma_1^{\text{far}}$) is consistent with the flux hopping and viscous jitter models~[\cref{fig:sc_fluctuation}\textbf{b}, inset]. We note that  $\Gamma_1\gg\Delta\Gamma_1$, which suggests that the noise peak near the critical temperature represents a noise channel distinct from the two noise sources discussed above. 

At higher fields, we isolate the higher temperature peak by subtracting the contributions of flux hopping and viscous jitter from the total noise to define $\Gamma_1'\equiv\Gamma_1-(\Gamma_1^{\text{hop}}+\Gamma_1^{\text{jitter}})$~[\cref{fig:sc_fluctuation}\textbf{c}]. The amplitude of the excess noise peak decreases slightly with field, and the peak lies just below $T_c$ at zero field and shifts downward by $\sim$10~K in a 129~G field. 

Several models have been proposed in the literature that describe noise near the superconducting transition, including current fluctuations of the normal metal and quasiparticles~\cite{chatterjee_single-spin_2022, dolgirev_characterizing_2022, liu_quantum_2025}~, Gaussian order-parameter fluctuations above $T_c$~\cite{aslamasov_influence_1968, romare_probing_2026, orgad_signatures_2026}, vortex-antivortex unbinding~\cite{curtis_probing_2024}, and other vortex dynamics~\cite{cheng_qubit_2026, coffey_unified_1991}. We rule out models that are inconsistent with our empirical observations~\cite[\cref{tab:noise_models}]{noauthor_see_nodate}, and find our data is consistent with a model of supercurrent fluctuations induced by free vortices. In a superconductor, thermally excited supercurrents decay when free vortices intersect their path~[\cref{fig:sc_fluctuation}\textbf{d}]~\cite{anderson_considerations_1966}. The supercurrent correlation time ($\tau_{\text{SC}}$) is related to how many free vortices are in the system, and how fast they are moving~\cite{coffey_unified_1991}:
\begin{equation}
    \frac{1}{\tau_{\text{SC}}} = 8\pi D\ n_v(B,T),
    \label{eq:sc_corr_time}
\end{equation}
where $D$ is the vortex diffusion constant and $n_v(B,T)$ is the number of free vortices. In a finite field, we take $n_v(B,T)=n_{f}(B,T)$, where
\begin{equation}
    n_f(B,T)= \frac{B}{\Phi_0}\exp\!\left(-\frac{U_{\text{free}}(B,T)}{k_BT}\right),
\end{equation}
is the number of free field-induced vortices. $U_{\text{free}}(B,T)$ is the energy barrier of the field-induced vortices~\cite[Methods \cref{sec:methods_temperatures}]{noauthor_see_nodate}. These decaying supercurrents modify the conductivity of the material~\cite{coffey_unified_1991}; the dissipative part of the conductivity results in a Lorentzian magnetic noise spectrum with a corner frequency given by $1/\tau_{\text{SC}}$. When 1/$\tau_{\text{SC}}$ crosses the NV center transition frequency, we observe a peak in $\Gamma_1$ whose amplitude is given by the bare superfluid stiffness. With increasing field, more vortices are introduced, increasing $n_f$ and making 1/$\tau_{\text{SC}}$ cross the NV center transition frequency at lower temperatures. 

However, near zero applied field (the 0.5~G dataset), we find that considering only field-induced vortices is insufficent to capture the magnitude and temperature dependence of the noise near $T_c$~(Extended Data~\cref{fig:SI_no_BKT}~\cite{noauthor_see_nodate}). In this regime, there are many candidate models that could describe the noise~\cite{chatterjee_single-spin_2022, dolgirev_characterizing_2022, liu_quantum_2025, aslamasov_influence_1968, romare_probing_2026, orgad_signatures_2026, curtis_probing_2024, cheng_qubit_2026}. However, many of these models produce similar signatures at zero applied field and at temperatures close to $T_c$; our experiments cannot quantitatively distinguish among them. Here, we consider one possible model that naturally follows from the supercurrent decay model described above. In this quasi-two-dimensional superconductor, the additional supercurrent decay rate at low field could be caused by thermally generated vortices near $T_c$, whose temperature-dependent density is given by the Berezinskii-Kosterlitz-Thouless form~\cite{halperin_resistive_1979}. This modifies the supercurrent decay rate (\cref{eq:sc_corr_time}) to
\begin{equation}
    \frac{1}{\tau_{\text{SC}}} = 8\pi D\left[n_{\text{BKT}}(T)\,\Theta(\tau)+n_f(B,T)\right],
\end{equation}
where $n_{\text{BKT}}(T)$ is the number of free vortex-anti-vortex pairs, $\tau=(T-T_{\text{BKT}})/{T_{\text{BKT}}}$, with $T_{\text{BKT}}$ as the Berezinskii-Kosterlitz-Thouless temperature~\cite{kosterlitz_ordering_1973}, and $\Theta(\tau)$ the step function. Adding this term to the fit for the full field-dependent dataset yields $T_{\text{BKT}}=91.4\pm0.5$~K. The ratio $T_{\text{BKT}}/T_c=0.96$ ($T_c=95.4$~K) is consistent with values measured in transport and magnetization experiments~\cite{zhang_two-dimensional_2023, li_strongly_2005, weyeneth_evidence_2009}.

We normalize the $\Gamma_1^{'}$ data by the fitted amplitude $A(T)$ and plot with the temperature axis rescaled to the fitted supercurrent decay rate in \cref{fig:sc_fluctuation}\textbf{e}. The shape of the renormalized data is independent of the applied field, showing that the temperature at which the peak appears results from the characteristic frequency associated with the supercurrent decay intersecting with the NV sensing band. A similar thermally activated supercurrent decay was used to explain the THz conductivity of underdoped BSCCO~\cite{corson_vanishing_1999}, suggesting that the observed fluctuations in the phase of the superconducting order parameter near $T_c$ can arise from the proliferation of free vortices~\cite{anderson_considerations_1966}. 

\section{VI. Multiparameter estimation, phase diagram, and conclusions}

Combining all the noise data above, we fit the entire temperature and magnetic field dependence of $\Gamma_1$ and $\Gamma_2$ to a single model with unconstrained parameters containing three mechanisms: vortex hopping, viscous jitter, and supercurrent fluctuations. Each mechanism shows up in different temperature and frequency ranges; as a result, the 22 free parameters of the model are mostly determined by different parts of the data. The model captures all of the salient features in temperature and field dependence, with good quantitative agreement (reduced $\chi^2$ = 1.18)~\cite[Methods \cref{sec:SI_joint_fit}]{noauthor_see_nodate}. For vortex hopping, the fit yields microscopic parameters of individual vortex hops. The inferred average hop distance $d=6.18\pm0.15$~nm is comparable to the spacing of defects imaged using scanning tunneling microscopy of BSCCO~\cite{zeljkovic_imaging_2012}, consistent with vortices hopping between nearby pinning sites. To the best of our knowledge, the fitted hop attempt rate $\Gamma_0=1.6\times10^9$~Hz has not been measured before, but its value is consistent with theoretical predictions~\cite{anderson_hard_1964}. Other parameters agree with independent measurements on BSCCO: the field scale of melting $B_0=1044\pm21$~G finds excellent agreement with Hall sensor measurements~\cite{zeldov_thermodynamic_1995}, and transport measurements under field report pinning barrier energy scales that are broadly consistent with our values of $U_0=624\pm51$~K and the slightly higher free vortex pinning barrier scale $U_0^{\text{SC}}=944\pm53$~K~\cite{palstra_dissipative_1990} (see the full table in~\cite[Methods \cref{tab:SI_fit_params}]{noauthor_see_nodate}).

\begin{figure*}[ht]
	\centering
	\includegraphics[width=127.5mm]{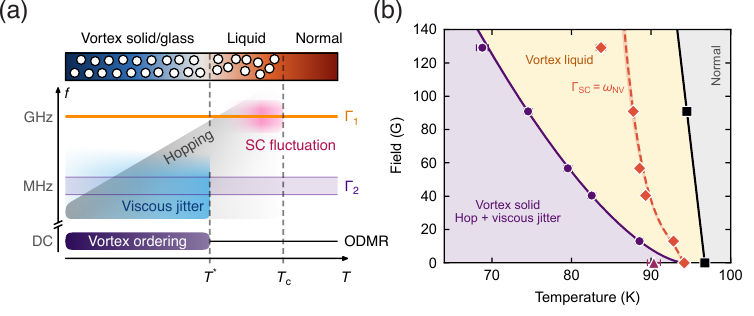}
	\caption{\textbf{Phase diagram of BSCCO from multimodal measurements.} 
    \textbf{a}, A summary illustration showing multiple physical phenomena in BSCCO across a wide temperature and frequency range that are jointly probed by different sensing modes of NV centers.
    \textbf{b}, Field-temperature phase diagram showing the vortex solid/glass phase, vortex liquid phase, and the normal state. Here, $\Gamma_{\text{SC}}=1/\tau_{\text{SC}}$ is the supercurrent decay rate and $\omega_{\text{NV}}$ is the NV center sensing frequency. The black squares show $T_c(B)$, the measured end of microwave-drive screening at 0 and 90.9~G~\cite[Methods \cref{sec:methods_temperatures}]{noauthor_see_nodate}. The purple dots show the $\Gamma_2$ drop, and the purple line is the fitted solid-to-liquid transition, which ends at $T_{m0}$ at zero field. The red diamonds show the peak temperature of the supercurrent fluctuation noise, and the dashed red line is the fitted scaling. The magenta triangle shows $T_{\text{BKT}}$.  
    }
\label{fig:summary}
\end{figure*}

We schematically summarize our observations in \cref{fig:summary}\textbf{a}, showing different vortex phenomena probed at different frequency bands and how they vary with temperature. These spatially resolved, multimodal observations enable us to draw a field-temperature phase diagram~[\cref{fig:summary}\textbf{b}] that shows boundaries between the vortex solid phase, the vortex liquid phase, and the superconducting transition. We can also identify the temperature at which the supercurrent relaxation is strongest in the NV relaxometry band, in the middle of the vortex liquid phase.

Here we have demonstrated that multimodal magnetic noise sensing and imaging enable quantitative interrogation of different microscopic models for dynamics. We have used this capability to disambiguate flux vortex hopping and jitter from thermal supercurrent fluctuations in BSCCO. Our work opens the door to study a wealth of phenomena in the cuprates and other unconventional superconductors, such as the dynamics of quasiparticles and vortices as a function of hole doping~\cite{vishik_photoemission_2018}, as well as their out-of-equilibrium dynamics under an applied current~\cite{zhang_detecting_2026}. While here we have only studied the superconducting phase, magnetic noise measurements of the strange metal and pseudogap phases may shed new light on the nature of such phases~\cite{corson_vanishing_1999, xu_vortex-like_2000, gomes_visualizing_2007}. A natural direction is to probe higher momentum excitations using NV centers that are within a few nanometers of the surface~\cite{sangtawesin_origins_2019}. Additionally, measuring two-point correlation functions~\cite{rovny_nanoscale_2022, le_wideband_2025, cheng_massively_2025, cambria_scalable_2025} and momentum-resolved magnetic noise spectral density~\cite{kazi_momentum-resolved_2026} may provide new insight by enabling access to anisotropy, periodicity, and correlation length scales of the dynamics. Beyond superconductors, the framework of quantitative, nanoscale, multimodal magnetic sensing demonstrated here will provide a unique perspective on other physical systems such as magnetic materials \cite{zhou_magnon_2021, xue_magnon_2026} and electronic systems \cite{kolkowitz_probing_2015, andersen_electron-phonon_2019}, and can be applied to other quantum sensors~\cite{feder_fluorescent-protein_2025}.

\bibliography{nv_bscco_sensing.bib}

@misc{liu_quantum_2025,
	title = {Quantum noise spectroscopy of superconducting dynamics in thin film {Bi}\$\_2\${Sr}\$\_2\${CaCu}\$\_2\${O}\$\_\{8+d\}\$},
	copyright = {arXiv.org perpetual, non-exclusive license},
	url = {https://arxiv.org/abs/2502.04439},
	doi = {10.48550/ARXIV.2502.04439},
	urldate = {2026-05-29},
	publisher = {arXiv},
	author = {Liu, Zhongyuan and Gong, Ruotian and Kim, Jaewon and Diessel, Oriana K. and Xu, Qiaozhi and Rehfuss, Zackary and Du, Xinyi and He, Guanghui and Singh, Abhishek and Eo, Yun Suk and Henriksen, Erik A. and Gu, G. D. and Yao, Norman Y. and Machado, Francisco and Ran, Sheng and Chatterjee, Shubhayu and Zu, Chong},
	year = {2025},
	note = {Version Number: 2},
}

@article{ferrari_distribution_1990,
	title = {Distribution of flux-pinning energies in {YBa} 2 {Cu} 3 {O} 7 {\ensuremath{-}} {\ensuremath{\delta}} and {Bi} 2 {Sr} 2 {CaCu} 2 {O} 8 + d from flux noise},
	volume = {64},
	copyright = {http://link.aps.org/licenses/aps-default-license},
	issn = {0031-9007},
	url = {https://link.aps.org/doi/10.1103/PhysRevLett.64.72},
	doi = {10.1103/PhysRevLett.64.72},
	language = {en},
	number = {1},
	urldate = {2026-11-23},
	journal = {Physical Review Letters},
	author = {Ferrari, M. J. and Johnson, Mark and Wellstood, Frederick C. and Clarke, John and Mitzi, D. and Rosenthal, P. A. and Eom, C. B. and Geballe, T. H. and Kapitulnik, A. and Beasley, M. R.},
	month = jan,
	year = {1990},
	pages = {72--75},
}

@article{weyeneth_evidence_2009,
	title = {Evidence for {Kosterlitz}-{Thouless} and three-dimensional {X} {Y} critical behavior in {Bi} 2 {Sr} 2 {CaCu} 2 {O} 8 + {\ensuremath{\delta}}},
	volume = {79},
	copyright = {http://link.aps.org/licenses/aps-default-license},
	issn = {1098-0121, 1550-235X},
	url = {https://link.aps.org/doi/10.1103/PhysRevB.79.214504},
	doi = {10.1103/PhysRevB.79.214504},
	language = {en},
	number = {21},
	urldate = {2026-12-08},
	journal = {Physical Review B},
	author = {Weyeneth, S. and Schneider, T. and Giannini, E.},
	month = jun,
	year = {2009},
	pages = {214504},
}

@article{li_strongly_2005,
	title = {Strongly nonlinear magnetization above \textit{{T}}$_{\textrm{ \textit{c} }}$ in {Bi}$_{\textrm{2}}$ {Sr}$_{\textrm{2}}$ {CaCu}$_{\textrm{2}}$ {O}$_{\textrm{8 + {\ensuremath{\delta}}}}$},
	volume = {72},
	issn = {0295-5075, 1286-4854},
	url = {https://iopscience.iop.org/article/10.1209/epl/i2005-10254-4},
	doi = {10.1209/epl/i2005-10254-4},
	number = {3},
	urldate = {2026-12-08},
	journal = {Europhysics Letters (EPL)},
	author = {Li, Lu and Wang, Yayu and Naughton, M. J and Ono, S and Ando, Yoichi and Ong, N. P},
	month = nov,
	year = {2005},
	pages = {451--457},
}

@article{zeljkovic_imaging_2012,
	title = {Imaging the {Impact} of {Single} {Oxygen} {Atoms} on {Superconducting} {Bi}$_{\textrm{2+y}}$ {Sr}$_{\textrm{2--y}}$ {CaCu}$_{\textrm{2}}$ {O}$_{\textrm{8+x}}$},
	volume = {337},
	issn = {0036-8075, 1095-9203},
	url = {https://www.science.org/doi/10.1126/science.1218648},
	doi = {10.1126/science.1218648},
	language = {en},
	number = {6092},
	urldate = {2026-12-08},
	journal = {Science},
	author = {Zeljkovic, Ilija and Xu, Zhijun and Wen, Jinsheng and Gu, Genda and Markiewicz, Robert S. and Hoffman, Jennifer E.},
	month = jul,
	year = {2012},
	pages = {320--323},
}

@article{bednorz_possible_1986,
	title = {Possible high {Tc} superconductivity in the {Ba}-{La}-{Cu}-{O} system},
	volume = {64},
	copyright = {http://www.springer.com/tdm},
	issn = {0722-3277, 1434-6036},
	shorttitle = {Possible {highT} c superconductivity in the {Ba}?},
	url = {http://link.springer.com/10.1007/BF01303701},
	doi = {10.1007/BF01303701},
	language = {en},
	number = {2},
	urldate = {2026-05-27},
	journal = {Zeitschrift f{\"u}r Physik B Condensed Matter},
	author = {Bednorz, J. G. and M{\"u}ller, K. A.},
	month = jun,
	year = {1986},
	pages = {189--193},
}

@article{abrikosov_magnetic_1957,
	title = {The magnetic properties of superconducting alloys},
	volume = {2},
	copyright = {https://www.elsevier.com/tdm/userlicense/1.0/},
	issn = {00223697},
	url = {https://linkinghub.elsevier.com/retrieve/pii/0022369757900835},
	doi = {10.1016/0022-3697(57)90083-5},
	language = {en},
	number = {3},
	urldate = {2026-12-06},
	journal = {Journal of Physics and Chemistry of Solids},
	author = {Abrikosov, A.A.},
	month = jan,
	year = {1957},
	pages = {199--208},
}

@article{zhang_two-dimensional_2023,
	title = {Two-dimensional superconducting nature of {Bi}$_{\textrm{2}}$ {Sr}$_{\textrm{2}}$ {CaCu}$_{\textrm{2}}$ {O}$_{\textrm{ 8+ \textit{{\ensuremath{\delta}}} }}$ thin films revealed by {BKT} transition},
	volume = {13},
	issn = {2046-2069},
	url = {https://pubs.rsc.org/ra/article/13/37/25797-25803/824081},
	doi = {10.1039/D3RA02701E},
	language = {en},
	number = {37},
	urldate = {2026-11-25},
	journal = {RSC Advances},
	author = {Zhang, Liping and Kang, Chaoyang and Liu, Chengyan and Wang, Kai and Zhang, Weifeng},
	year = {2023},
	pages = {25797--25803},
}

@article{vishik_photoemission_2018,
	title = {Photoemission perspective on pseudogap, superconducting fluctuations, and charge order in cuprates: a review of recent progress},
	volume = {81},
	issn = {0034-4885, 1361-6633},
	shorttitle = {Photoemission perspective on pseudogap, superconducting fluctuations, and charge order in cuprates},
	url = {https://iopscience.iop.org/article/10.1088/1361-6633/aaba96},
	doi = {10.1088/1361-6633/aaba96},
	number = {6},
	urldate = {2026-11-25},
	journal = {Reports on Progress in Physics},
	author = {Vishik, I M},
	month = jun,
	year = {2018},
	pages = {062501},
}

@article{damascelli_angle-resolved_2003,
	title = {Angle-resolved photoemission studies of the cuprate superconductors},
	volume = {75},
	copyright = {http://link.aps.org/licenses/aps-default-license},
	issn = {0034-6861, 1539-0756},
	url = {https://link.aps.org/doi/10.1103/RevModPhys.75.473},
	doi = {10.1103/RevModPhys.75.473},
	language = {en},
	number = {2},
	urldate = {2026-11-24},
	journal = {Reviews of Modern Physics},
	author = {Damascelli, Andrea and Hussain, Zahid and Shen, Zhi-Xun},
	month = apr,
	year = {2003},
	pages = {473--541},
}

@article{keimer_quantum_2015,
	title = {From quantum matter to high-temperature superconductivity in copper oxides},
	volume = {518},
	issn = {0028-0836, 1476-4687},
	url = {https://www.nature.com/articles/nature14165},
	doi = {10.1038/nature14165},
	language = {en},
	number = {7538},
	urldate = {2026-11-24},
	journal = {Nature},
	author = {Keimer, B. and Kivelson, S. A. and Norman, M. R. and Uchida, S. and Zaanen, J.},
	month = feb,
	year = {2015},
	pages = {179--186},
}

@article{curtis_probing_2024,
	title = {Probing the {Berezinskii}-{Kosterlitz}-{Thouless} vortex unbinding transition in two-dimensional superconductors using local noise magnetometry},
	volume = {110},
	issn = {2469-9950, 2469-9969},
	url = {https://link.aps.org/doi/10.1103/PhysRevB.110.144518},
	doi = {10.1103/PhysRevB.110.144518},
	language = {en},
	number = {14},
	urldate = {2026-11-23},
	journal = {Physical Review B},
	author = {Curtis, Jonathan B. and Maksimovic, Nikola and Poniatowski, Nicholas R. and Yacoby, Amir and Halperin, Bertrand and Narang, Prineha and Demler, Eugene},
	month = oct,
	year = {2024},
	pages = {144518},
}

@article{oral_direct_1998,
	title = {Direct {Observation} of {Melting} of the {Vortex} {Solid} in {Bi} 2 {Sr} 2 {CaCu} 2 {O} 8 + {\ensuremath{\delta}} {Single} {Crystals}},
	volume = {80},
	copyright = {http://link.aps.org/licenses/aps-default-license},
	issn = {0031-9007, 1079-7114},
	url = {https://link.aps.org/doi/10.1103/PhysRevLett.80.3610},
	doi = {10.1103/PhysRevLett.80.3610},
	language = {en},
	number = {16},
	urldate = {2026-11-23},
	journal = {Physical Review Letters},
	author = {Oral, A. and Barnard, J. C. and Bending, S. J. and Kaya, I. I. and Ooi, S. and Tamegai, T. and Henini, M.},
	month = apr,
	year = {1998},
	pages = {3610--3613},
}

@article{anderson_considerations_1966,
	title = {Considerations on the {Flow} of {Superfluid} {Helium}},
	volume = {38},
	copyright = {http://link.aps.org/licenses/aps-default-license},
	issn = {0034-6861},
	url = {https://link.aps.org/doi/10.1103/RevModPhys.38.298},
	doi = {10.1103/RevModPhys.38.298},
	language = {en},
	number = {2},
	urldate = {2026-11-23},
	journal = {Reviews of Modern Physics},
	author = {Anderson, P. W.},
	month = apr,
	year = {1966},
	pages = {298--310},
}

@article{bachman_high-field_1998,
	title = {High-{Field} {Vortex} {Dynamics} in {YBa} 2 {Cu} 3 {O} 7 from {O} 17 {Nuclear} {Magnetic} {Resonance}},
	volume = {80},
	copyright = {http://link.aps.org/licenses/aps-default-license},
	issn = {0031-9007, 1079-7114},
	url = {https://link.aps.org/doi/10.1103/PhysRevLett.80.1726},
	doi = {10.1103/PhysRevLett.80.1726},
	language = {en},
	number = {8},
	urldate = {2026-11-23},
	journal = {Physical Review Letters},
	author = {Bachman, H. N. and Reyes, A. P. and Mitrovic, V. F. and Halperin, W. P. and Kleinhammes, A. and Kuhns, P. and Moulton, W. G.},
	month = feb,
	year = {1998},
	pages = {1726--1729},
}

@article{coffey_unified_1991,
	title = {Unified theory of effects of vortex pinning and flux creep upon the rf surface impedance of type-{II} superconductors},
	volume = {67},
	copyright = {http://link.aps.org/licenses/aps-default-license},
	issn = {0031-9007},
	url = {https://link.aps.org/doi/10.1103/PhysRevLett.67.386},
	doi = {10.1103/PhysRevLett.67.386},
	language = {en},
	number = {3},
	urldate = {2026-11-23},
	journal = {Physical Review Letters},
	author = {Coffey, Mark W. and Clem, John R.},
	month = jul,
	year = {1991},
	pages = {386--389},
}

@article{gittleman_radio-frequency_1966,
	title = {Radio-{Frequency} {Resistance} in the {Mixed} {State} for {Subcritical} {Currents}},
	volume = {16},
	copyright = {http://link.aps.org/licenses/aps-default-license},
	issn = {0031-9007},
	url = {https://link.aps.org/doi/10.1103/PhysRevLett.16.734},
	doi = {10.1103/PhysRevLett.16.734},
	language = {en},
	number = {17},
	urldate = {2026-11-23},
	journal = {Physical Review Letters},
	author = {Gittleman, Jonathan I. and Rosenblum, Bruce},
	month = apr,
	year = {1966},
	pages = {734--736},
}

@article{lee_correlation_1995,
	title = {Correlation of {Vortex} {Motion} in {High}- {T} c {Superconductors}},
	volume = {74},
	copyright = {http://link.aps.org/licenses/aps-default-license},
	issn = {0031-9007, 1079-7114},
	url = {https://link.aps.org/doi/10.1103/PhysRevLett.74.2796},
	doi = {10.1103/PhysRevLett.74.2796},
	language = {en},
	number = {14},
	urldate = {2026-11-23},
	journal = {Physical Review Letters},
	author = {Lee, Thomas S. and Missert, N. and Sagdahl, Lise T. and Clarke, John and Clem, John R. and Char, K. and Eckstein, J. N. and Fork, D. K. and Lombardo, L. and Kapitulnik, A. and Schneemeyer, L. F. and Waszczak, J. V. and Van Dover, R. B.},
	month = apr,
	year = {1995},
	pages = {2796--2799},
}

@article{aslamasov_influence_1968,
	title = {The influence of fluctuation pairing of electrons on the conductivity of normal metal},
	volume = {26},
	copyright = {https://www.elsevier.com/tdm/userlicense/1.0/},
	issn = {03759601},
	url = {https://linkinghub.elsevier.com/retrieve/pii/0375960168906233},
	doi = {10.1016/0375-9601(68)90623-3},
	language = {en},
	number = {6},
	urldate = {2026-11-23},
	journal = {Physics Letters A},
	author = {Aslamasov, L.G. and Larkin, A.I.},
	month = feb,
	year = {1968},
	pages = {238--239},
}

@article{dolgirev_characterizing_2022,
	title = {Characterizing two-dimensional superconductivity via nanoscale noise magnetometry with single-spin qubits},
	volume = {105},
	issn = {2469-9950, 2469-9969},
	url = {https://link.aps.org/doi/10.1103/PhysRevB.105.024507},
	doi = {10.1103/PhysRevB.105.024507},
	language = {en},
	number = {2},
	urldate = {2025-09-11},
	journal = {Physical Review B},
	author = {Dolgirev, Pavel E. and Chatterjee, Shubhayu and Esterlis, Ilya and Zibrov, Alexander A. and Lukin, Mikhail D. and Yao, Norman Y. and Demler, Eugene},
	month = jan,
	year = {2022},
	pages = {024507},
}

@article{chatterjee_single-spin_2022,
	title = {Single-spin qubit magnetic spectroscopy of two-dimensional superconductivity},
	volume = {4},
	issn = {2643-1564},
	url = {https://link.aps.org/doi/10.1103/PhysRevResearch.4.L012001},
	doi = {10.1103/PhysRevResearch.4.L012001},
	language = {en},
	number = {1},
	urldate = {2025-09-11},
	journal = {Physical Review Research},
	author = {Chatterjee, Shubhayu and Dolgirev, Pavel E. and Esterlis, Ilya and Zibrov, Alexander A. and Lukin, Mikhail D. and Yao, Norman Y. and Demler, Eugene},
	month = jan,
	year = {2022},
	pages = {L012001},
}

@misc{orgad_signatures_2026,
	title = {Signatures of {Gaussian} superconducting fluctuations in nonlocal noise magnetometry},
	url = {http://arxiv.org/abs/2605.18970},
	doi = {10.48550/arXiv.2605.18970},
	language = {en},
	urldate = {2026-08-03},
	publisher = {arXiv},
	author = {Orgad, Dror},
	month = may,
	year = {2026},
	note = {arXiv:2605.18970 [cond-mat.supr-con]},
}

@article{nelson_universal_1977,
	title = {Universal {Jump} in the {Superfluid} {Density} of {Two}-{Dimensional} {Superfluids}},
	volume = {39},
	copyright = {http://link.aps.org/licenses/aps-default-license},
	issn = {0031-9007},
	url = {https://link.aps.org/doi/10.1103/PhysRevLett.39.1201},
	doi = {10.1103/PhysRevLett.39.1201},
	language = {en},
	number = {19},
	urldate = {2026-11-22},
	journal = {Physical Review Letters},
	author = {Nelson, David R. and Kosterlitz, J. M.},
	month = nov,
	year = {1977},
	pages = {1201--1205},
}

@article{halperin_resistive_1979,
	title = {Resistive transition in superconducting films},
	volume = {36},
	copyright = {http://www.springer.com/tdm},
	issn = {0022-2291, 1573-7357},
	url = {http://link.springer.com/10.1007/BF00116988},
	doi = {10.1007/BF00116988},
	language = {en},
	number = {5-6},
	urldate = {2026-11-22},
	journal = {Journal of Low Temperature Physics},
	author = {Halperin, B. I. and Nelson, David R.},
	month = sep,
	year = {1979},
	pages = {599--616},
}

@article{gomes_visualizing_2007,
	title = {Visualizing pair formation on the atomic scale in the high-{Tc} superconductor {Bi2Sr2CaCu2O8}+{\ensuremath{\delta}}},
	volume = {447},
	copyright = {http://www.springer.com/tdm},
	issn = {0028-0836, 1476-4687},
	url = {https://www.nature.com/articles/nature05881},
	doi = {10.1038/nature05881},
	language = {en},
	number = {7144},
	urldate = {2026-11-22},
	journal = {Nature},
	author = {Gomes, Kenjiro K. and Pasupathy, Abhay N. and Pushp, Aakash and Ono, Shimpei and Ando, Yoichi and Yazdani, Ali},
	month = may,
	year = {2007},
	pages = {569--572},
}

@article{xu_vortex-like_2000,
	title = {Vortex-like excitations and the onset of superconducting phase fluctuation in underdoped {La2}-{xSrxCuO4}},
	volume = {406},
	issn = {0028-0836, 1476-4687},
	url = {https://www.nature.com/articles/35020016},
	doi = {10.1038/35020016},
	language = {en},
	number = {6795},
	urldate = {2026-11-22},
	journal = {Nature},
	author = {Xu, Z. A. and Ong, N. P. and Wang, Y. and Kakeshita, T. and Uchida, S.},
	month = aug,
	year = {2000},
	pages = {486--488},
}

@article{corson_vanishing_1999,
	title = {Vanishing of phase coherence in underdoped {Bi2Sr2CaCu2O8}+{\ensuremath{\delta}}},
	volume = {398},
	copyright = {http://www.springer.com/tdm},
	issn = {0028-0836, 1476-4687},
	url = {https://www.nature.com/articles/18402},
	doi = {10.1038/18402},
	language = {en},
	number = {6724},
	urldate = {2026-11-22},
	journal = {Nature},
	author = {Corson, J. and Mallozzi, R. and Orenstein, J. and Eckstein, J. N. and Bozovic, I.},
	month = mar,
	year = {1999},
	pages = {221--223},
}

@article{kucera_magnetic-field_1992,
	title = {Magnetic-field and temperature dependence of the thermally activated dissipation in thin films of {Bi} 2 {Sr} 2 {CaCu} 2 {O} 8 + {\ensuremath{\delta}}},
	volume = {46},
	copyright = {http://link.aps.org/licenses/aps-default-license},
	issn = {0163-1829, 1095-3795},
	url = {https://link.aps.org/doi/10.1103/PhysRevB.46.11004},
	doi = {10.1103/PhysRevB.46.11004},
	language = {en},
	number = {17},
	urldate = {2026-11-18},
	journal = {Physical Review B},
	author = {Kucera, J. T. and Orlando, T. P. and Virshup, G. and Eckstein, J. N.},
	month = nov,
	year = {1992},
	pages = {11004--11013},
}

@article{kosterlitz_ordering_1973,
	title = {Ordering, metastability and phase transitions in two-dimensional systems},
	volume = {6},
	issn = {0022-3719},
	url = {https://iopscience.iop.org/article/10.1088/0022-3719/6/7/010},
	doi = {10.1088/0022-3719/6/7/010},
	number = {7},
	urldate = {2026-11-17},
	journal = {Journal of Physics C: Solid State Physics},
	author = {Kosterlitz, J M and Thouless, D J},
	month = apr,
	year = {1973},
	pages = {1181--1203},
}

@article{bardeen_theory_1965,
	title = {Theory of the {Motion} of {Vortices} in {Superconductors}},
	volume = {140},
	copyright = {http://link.aps.org/licenses/aps-default-license},
	issn = {0031-899X},
	url = {https://link.aps.org/doi/10.1103/PhysRev.140.A1197},
	doi = {10.1103/PhysRev.140.A1197},
	language = {en},
	number = {4A},
	urldate = {2026-11-17},
	journal = {Physical Review},
	author = {Bardeen, John and Stephen, M. J.},
	month = nov,
	year = {1965},
	pages = {A1197--A1207},
}

@article{hauf_chemical_2011,
	title = {Chemical control of the charge state of nitrogen-vacancy centers in diamond},
	volume = {83},
	copyright = {http://link.aps.org/licenses/aps-default-license},
	issn = {1098-0121, 1550-235X},
	url = {https://link.aps.org/doi/10.1103/PhysRevB.83.081304},
	doi = {10.1103/PhysRevB.83.081304},
	language = {en},
	number = {8},
	urldate = {2026-10-02},
	journal = {Physical Review B},
	author = {Hauf, M. V. and Grotz, B. and Naydenov, B. and Dankerl, M. and Pezzagna, S. and Meijer, J. and Jelezko, F. and Wrachtrup, J. and Stutzmann, M. and Reinhard, F. and Garrido, J. A.},
	month = feb,
	year = {2011},
	pages = {081304},
}

@misc{romare_probing_2026,
	title = {Probing nonlocal superconducting fluctuations with covariance noise magnetometry},
	url = {http://arxiv.org/abs/2607.24906},
	doi = {10.48550/arXiv.2607.24906},
	urldate = {2026-10-01},
	publisher = {arXiv},
	author = {Romare, Gustav and Esterlis, Ilya and Kolkowitz, Shimon and Levchenko, Alex},
	month = jul,
	year = {2026},
	note = {arXiv:2607.24906 [cond-mat.supr-con]},
}

@article{feder_fluorescent-protein_2025,
	title = {A fluorescent-protein spin qubit},
	volume = {645},
	copyright = {2025 The Author(s)},
	issn = {1476-4687},
	url = {https://www.nature.com/articles/s41586-025-09417-w},
	doi = {10.1038/s41586-025-09417-w},
	language = {en},
	number = {8079},
	urldate = {2026-09-30},
	journal = {Nature},
	publisher = {Nature Publishing Group},
	author = {Feder, Jacob S. and Soloway, Benjamin S. and Verma, Shreya and Geng, Zhi Z. and Wang, Shihao and Kifle, Bethel B. and Riendeau, Emmeline G. and Tsaturyan, Yeghishe and Weiss, Leah R. and Xie, Mouzhe and Huang, Jun and Esser-Kahn, Aaron and Gagliardi, Laura and Awschalom, David D. and Maurer, Peter C.},
	month = sep,
	year = {2025},
	pages = {73--79},
}

@article{chudnovsky_pinning_1990,
	title = {Pinning by oxygen vacancies in high- {T} c superconductors},
	volume = {65},
	copyright = {http://link.aps.org/licenses/aps-default-license},
	issn = {0031-9007},
	url = {https://link.aps.org/doi/10.1103/PhysRevLett.65.3060},
	doi = {10.1103/PhysRevLett.65.3060},
	language = {en},
	number = {24},
	urldate = {2026-09-29},
	journal = {Physical Review Letters},
	author = {Chudnovsky, E. M.},
	month = dec,
	year = {1990},
	pages = {3060--3062},
}

@article{blatter_vortices_1994,
	title = {Vortices in high-temperature superconductors},
	volume = {66},
	copyright = {http://link.aps.org/licenses/aps-default-license},
	issn = {0034-6861, 1539-0756},
	url = {https://link.aps.org/doi/10.1103/RevModPhys.66.1125},
	doi = {10.1103/RevModPhys.66.1125},
	language = {en},
	number = {4},
	urldate = {2025-10-15},
	journal = {Reviews of Modern Physics},
	author = {Blatter, G. and Feigel'man, M. V. and Geshkenbein, V. B. and Larkin, A. I. and Vinokur, V. M.},
	month = oct,
	year = {1994},
	pages = {1125--1388},
}

@article{anderson_hard_1964,
	title = {Hard {Superconductivity}: {Theory} of the {Motion} of {Abrikosov} {Flux} {Lines}},
	volume = {36},
	copyright = {http://link.aps.org/licenses/aps-default-license},
	issn = {0034-6861},
	shorttitle = {Hard {Superconductivity}},
	url = {https://link.aps.org/doi/10.1103/RevModPhys.36.39},
	doi = {10.1103/RevModPhys.36.39},
	language = {en},
	number = {1},
	urldate = {2026-08-26},
	journal = {Reviews of Modern Physics},
	author = {Anderson, P. W. and Kim, Y. B.},
	month = jan,
	year = {1964},
	pages = {39--43},
}

@article{anderson_theory_1962,
	title = {Theory of {Flux} {Creep} in {Hard} {Superconductors}},
	volume = {9},
	copyright = {http://link.aps.org/licenses/aps-default-license},
	issn = {0031-9007},
	url = {https://link.aps.org/doi/10.1103/PhysRevLett.9.309},
	doi = {10.1103/PhysRevLett.9.309},
	language = {en},
	number = {7},
	urldate = {2026-08-26},
	journal = {Physical Review Letters},
	author = {Anderson, P. W.},
	month = oct,
	year = {1962},
	pages = {309--311},
}

@misc{kazi_momentum-resolved_2026,
	title = {Momentum-resolved quantum noise spectroscopy using ensembles of diamond quantum sensors},
	url = {http://arxiv.org/abs/2609.09571},
	doi = {10.48550/arXiv.2609.09571},
	language = {en},
	urldate = {2026-09-15},
	publisher = {arXiv},
	author = {Kazi, Zeeshawn and Cheng, Kai-Hung and Rovny, Jared and Leon, Nathalie P. de},
	month = sep,
	year = {2026},
	note = {arXiv:2609.09571 [quant-ph]},
}

@article{sangtawesin_origins_2019,
	title = {Origins of {Diamond} {Surface} {Noise} {Probed} by {Correlating} {Single}-{Spin} {Measurements} with {Surface} {Spectroscopy}},
	volume = {9},
	issn = {2160-3308},
	url = {https://link.aps.org/doi/10.1103/PhysRevX.9.031052},
	doi = {10.1103/PhysRevX.9.031052},
	language = {en},
	number = {3},
	urldate = {2026-06-02},
	journal = {Physical Review X},
	author = {Sangtawesin, Sorawis and Dwyer, Bo L. and Srinivasan, Srikanth and Allred, James J. and Rodgers, Lila V. H. and De Greve, Kristiaan and Stacey, Alastair and Dontschuk, Nikolai and O'Donnell, Kane M. and Hu, Di and Evans, D. Andrew and Jaye, Cherno and Fischer, Daniel A. and Markham, Matthew L. and Twitchen, Daniel J. and Park, Hongkun and Lukin, Mikhail D. and De Leon, Nathalie P.},
	month = sep,
	year = {2019},
	pages = {031052},
}

@article{cambria_scalable_2025,
	title = {Scalable {Parallel} {Measurement} of {Individual} {Nitrogen}-{Vacancy} {Centers}},
	volume = {15},
	issn = {2160-3308},
	url = {https://link.aps.org/doi/10.1103/jdzq-jbfz},
	doi = {10.1103/jdzq-jbfz},
	language = {en},
	number = {3},
	urldate = {2026-05-31},
	journal = {Physical Review X},
	author = {Cambria, Matthew and Chand, Saroj and Reiter, Caitlin Mary and Kolkowitz, Shimon},
	month = jul,
	year = {2025},
	pages = {031015},
}

@article{thiel_quantitative_2016,
	title = {Quantitative nanoscale vortex imaging using a cryogenic quantum magnetometer},
	volume = {11},
	issn = {1748-3387, 1748-3395},
	url = {https://www.nature.com/articles/nnano.2016.63},
	doi = {10.1038/nnano.2016.63},
	language = {en},
	number = {8},
	urldate = {2026-05-29},
	journal = {Nature Nanotechnology},
	author = {Thiel, L. and Rohner, D. and Ganzhorn, M. and Appel, P. and Neu, E. and M{\"u}ller, B. and Kleiner, R. and Koelle, D. and Maletinsky, P.},
	month = aug,
	year = {2016},
	pages = {677--681},
}

@article{casola_probing_2018,
	title = {Probing condensed matter physics with magnetometry based on nitrogen-vacancy centres in diamond},
	volume = {3},
	issn = {2058-8437},
	url = {https://www.nature.com/articles/natrevmats201788},
	doi = {10.1038/natrevmats.2017.88},
	language = {en},
	number = {1},
	urldate = {2026-05-29},
	journal = {Nature Reviews Materials},
	author = {Casola, Francesco and Van Der Sar, Toeno and Yacoby, Amir},
	month = jan,
	year = {2018},
	pages = {17088},
}

@article{xue_magnon_2026,
	title = {Magnon hydrodynamics in an atomically thin ferromagnet},
	volume = {392},
	issn = {0036-8075, 1095-9203},
	url = {https://www.science.org/doi/10.1126/science.adp2397},
	doi = {10.1126/science.adp2397},
	language = {en},
	number = {6800},
	urldate = {2026-05-29},
	journal = {Science},
	author = {Xue, Ruolan and Maksimovic, Nikola and Dolgirev, Pavel E. and Xia, Li-Qiao and M{\"u}ller, Aaron and Kitagawa, Ryota and Machado, Francisco and Klein, Dahlia R. and MacNeill, David and Watanabe, Kenji and Taniguchi, Takashi and Jarillo-Herrero, Pablo and Lukin, Mikhail D. and Demler, Eugene and Yacoby, Amir},
	month = may,
	year = {2026},
	pages = {873--878},
}

@article{zhou_magnon_2021,
	title = {A magnon scattering platform},
	volume = {118},
	issn = {0027-8424, 1091-6490},
	url = {https://pnas.org/doi/full/10.1073/pnas.2019473118},
	doi = {10.1073/pnas.2019473118},
	language = {en},
	number = {25},
	urldate = {2026-05-29},
	journal = {Proceedings of the National Academy of Sciences},
	author = {Zhou, Tony X. and Carmiggelt, Joris J. and G{\"a}chter, Lisa M. and Esterlis, Ilya and Sels, Dries and St{\"o}hr, Rainer J. and Du, Chunhui and Fernandez, Daniel and Rodriguez-Nieva, Joaquin F. and B{\"u}ttner, Felix and Demler, Eugene and Yacoby, Amir},
	month = jun,
	year = {2021},
	pages = {e2019473118},
}

@article{bhattacharyya_imaging_2024,
	title = {Imaging the {Meissner} effect in hydride superconductors using quantum sensors},
	volume = {627},
	issn = {0028-0836, 1476-4687},
	url = {https://www.nature.com/articles/s41586-024-07026-7},
	doi = {10.1038/s41586-024-07026-7},
	language = {en},
	number = {8002},
	urldate = {2026-05-29},
	journal = {Nature},
	author = {Bhattacharyya, P. and Chen, W. and Huang, X. and Chatterjee, S. and Huang, B. and Kobrin, B. and Lyu, Y. and Smart, T. J. and Block, M. and Wang, E. and Wang, Z. and Wu, W. and Hsieh, S. and Ma, H. and Mandyam, S. and Chen, B. and Davis, E. and Geballe, Z. M. and Zu, C. and Struzhkin, V. and Jeanloz, R. and Moore, J. E. and Cui, T. and Galli, G. and Halperin, B. I. and Laumann, C. R. and Yao, N. Y.},
	month = mar,
	year = {2024},
	pages = {73--79},
}

@article{kolkowitz_probing_2015,
	title = {Probing {Johnson} noise and ballistic transport in normal metals with a single-spin qubit},
	volume = {347},
	copyright = {http://www.sciencemag.org/about/science-licenses-journal-article-reuse},
	issn = {0036-8075, 1095-9203},
	url = {https://www.science.org/doi/10.1126/science.aaa4298},
	doi = {10.1126/science.aaa4298},
	language = {en},
	number = {6226},
	urldate = {2026-05-29},
	journal = {Science},
	author = {Kolkowitz, S. and Safira, A. and High, A. A. and Devlin, R. C. and Choi, S. and Unterreithmeier, Q. P. and Patterson, D. and Zibrov, A. S. and Manucharyan, V. E. and Park, H. and Lukin, M. D.},
	month = mar,
	year = {2015},
	pages = {1129--1132},
}

@article{andersen_electron-phonon_2019,
	title = {Electron-phonon instability in graphene revealed by global and local noise probes},
	volume = {364},
	issn = {0036-8075, 1095-9203},
	url = {https://www.science.org/doi/10.1126/science.aaw2104},
	doi = {10.1126/science.aaw2104},
	language = {en},
	number = {6436},
	urldate = {2026-05-29},
	journal = {Science},
	author = {Andersen, Trond I. and Dwyer, Bo L. and Sanchez-Yamagishi, Javier D. and Rodriguez-Nieva, Joaquin F. and Agarwal, Kartiek and Watanabe, Kenji and Taniguchi, Takashi and Demler, Eugene A. and Kim, Philip and Park, Hongkun and Lukin, Mikhail D.},
	month = apr,
	year = {2019},
	pages = {154--157},
}

@article{le_wideband_2025,
	title = {Wideband {Covariance} {Magnetometry} below the {Diffraction} {Limit}},
	volume = {135},
	issn = {0031-9007, 1079-7114},
	url = {https://link.aps.org/doi/10.1103/7xlj-52xt},
	doi = {10.1103/7xlj-52xt},
	language = {en},
	number = {17},
	urldate = {2026-05-28},
	journal = {Physical Review Letters},
	author = {Le, Xuan Hoang and Dolgirev, Pavel E. and Put, Piotr and Peterson, Eric L. and Pillai, Arjun and Zibrov, Alexander A. and Demler, Eugene and Park, Hongkun and Lukin, Mikhail D.},
	month = oct,
	year = {2025},
	pages = {170803},
}

@article{cheng_massively_2025,
	title = {Massively {Multiplexed} {Nanoscale} {Magnetometry} with {Diamond} {Quantum} {Sensors}},
	volume = {15},
	issn = {2160-3308},
	url = {https://link.aps.org/doi/10.1103/t8fz-3tzs},
	doi = {10.1103/t8fz-3tzs},
	language = {en},
	number = {3},
	urldate = {2026-05-28},
	journal = {Physical Review X},
	author = {Cheng, Kai-Hung and Kazi, Zeeshawn and Rovny, Jared and Zhang, Bichen and Nassar, Lila S. and Thompson, Jeff D. and De Leon, Nathalie P.},
	month = jul,
	year = {2025},
	pages = {031014},
}

@article{rovny_nanoscale_2022,
	title = {Nanoscale covariance magnetometry with diamond quantum sensors},
	volume = {378},
	issn = {0036-8075, 1095-9203},
	url = {https://www.science.org/doi/10.1126/science.ade9858},
	doi = {10.1126/science.ade9858},
	language = {en},
	number = {6626},
	urldate = {2026-05-28},
	journal = {Science},
	author = {Rovny, Jared and Yuan, Zhiyang and Fitzpatrick, Mattias and Abdalla, Ahmed I. and Futamura, Laura and Fox, Carter and Cambria, Matthew Carl and Kolkowitz, Shimon and De Leon, Nathalie P.},
	month = dec,
	year = {2022},
	pages = {1301--1305},
}

@article{rovny_nanoscale_2024,
	title = {Nanoscale diamond quantum sensors for many-body physics},
	volume = {6},
	issn = {2522-5820},
	url = {https://www.nature.com/articles/s42254-024-00775-4},
	doi = {10.1038/s42254-024-00775-4},
	language = {en},
	number = {12},
	urldate = {2026-05-28},
	journal = {Nature Reviews Physics},
	author = {Rovny, Jared and Gopalakrishnan, Sarang and Jayich, Ania C. Bleszynski and Maletinsky, Patrick and Demler, Eugene and De Leon, Nathalie P.},
	month = nov,
	year = {2024},
	pages = {753--768},
}

@article{palstra_dissipative_1990,
	title = {Dissipative flux motion in high-temperature superconductors},
	volume = {41},
	copyright = {http://link.aps.org/licenses/aps-default-license},
	issn = {0163-1829, 1095-3795},
	url = {https://link.aps.org/doi/10.1103/PhysRevB.41.6621},
	doi = {10.1103/PhysRevB.41.6621},
	language = {en},
	number = {10},
	urldate = {2026-05-27},
	journal = {Physical Review B},
	author = {Palstra, T. T. M. and Batlogg, B. and Van Dover, R. B. and Schneemeyer, L. F. and Waszczak, J. V.},
	month = apr,
	year = {1990},
	pages = {6621--6632},
}

@article{reyes_vortex_1997,
	title = {Vortex melting in polycrystalline {YBa} 2 {Cu} 3 {O} 7 from {O} 17 {NMR}},
	volume = {55},
	copyright = {http://link.aps.org/licenses/aps-default-license},
	issn = {0163-1829, 1095-3795},
	url = {https://link.aps.org/doi/10.1103/PhysRevB.55.R14737},
	doi = {10.1103/PhysRevB.55.R14737},
	language = {en},
	number = {22},
	urldate = {2026-05-27},
	journal = {Physical Review B},
	author = {Reyes, A. P. and Tang, X. P. and Bachman, H. N. and Halperin, W. P. and Martindale, J. A. and Hammel, P. C.},
	month = jun,
	year = {1997},
	pages = {R14737--R14740},
}

@article{cubitt_direct_1993,
	title = {Direct observation of magnetic flux lattice melting and decomposition in the high-{Tc} superconductor {Bi2}.{15Sr1}.{95CaCu2O8}+x},
	volume = {365},
	copyright = {http://www.springer.com/tdm},
	issn = {0028-0836, 1476-4687},
	url = {https://www.nature.com/articles/365407a0},
	doi = {10.1038/365407a0},
	language = {en},
	number = {6445},
	urldate = {2026-05-27},
	journal = {Nature},
	author = {Cubitt, R. and Forgan, E. M. and Yang, G. and Lee, S. L. and Paul, D. McK. and Mook, H. A. and Yethiraj, M. and Kes, P. H. and Li, T. W. and Menovsky, A. A. and Tarnawski, Z. and Mortensen, K.},
	month = sep,
	year = {1993},
	pages = {407--411},
}

@article{zeldov_thermodynamic_1995,
	title = {Thermodynamic observation of first-order vortex-lattice melting transition in {Bi2Sr2CaCu2O8}},
	volume = {375},
	copyright = {http://www.springer.com/tdm},
	issn = {0028-0836, 1476-4687},
	url = {https://www.nature.com/articles/375373a0},
	doi = {10.1038/375373a0},
	language = {en},
	number = {6530},
	urldate = {2026-05-27},
	journal = {Nature},
	author = {Zeldov, E. and Majer, D. and Konczykowski, M. and Geshkenbein, V. B. and Vinokur, V. M. and Shtrikman, H.},
	month = jun,
	year = {1995},
	pages = {373--376},
}

@article{fisher_thermal_1991,
	title = {Thermal fluctuations, quenched disorder, phase transitions, and transport in type-{II} superconductors},
	volume = {43},
	copyright = {http://link.aps.org/licenses/aps-default-license},
	issn = {0163-1829, 1095-3795},
	url = {https://link.aps.org/doi/10.1103/PhysRevB.43.130},
	doi = {10.1103/PhysRevB.43.130},
	language = {en},
	number = {1},
	urldate = {2026-05-27},
	journal = {Physical Review B},
	author = {Fisher, Daniel S. and Fisher, Matthew P. A. and Huse, David A.},
	month = jan,
	year = {1991},
	pages = {130--159},
}

@article{yeshurun_magnetic_1996,
	title = {Magnetic relaxation in high-temperature superconductors},
	volume = {68},
	copyright = {http://link.aps.org/licenses/aps-default-license},
	issn = {0034-6861, 1539-0756},
	url = {https://link.aps.org/doi/10.1103/RevModPhys.68.911},
	doi = {10.1103/RevModPhys.68.911},
	language = {en},
	number = {3},
	urldate = {2026-05-27},
	journal = {Reviews of Modern Physics},
	author = {Yeshurun, Y. and Malozemoff, A. P. and Shaulov, A.},
	month = jul,
	year = {1996},
	pages = {911--949},
}

@article{maeda_new_1988,
	title = {A {New} {High}-{T}$_{\textrm{c}}$ {Oxide} {Superconductor} without a {Rare} {Earth} {Element}},
	volume = {27},
	issn = {0021-4922, 1347-4065},
	url = {https://iopscience.iop.org/article/10.1143/JJAP.27.L209},
	doi = {10.1143/JJAP.27.L209},
	number = {2A},
	urldate = {2026-05-27},
	journal = {Japanese Journal of Applied Physics},
	author = {Maeda, Hiroshi and Tanaka, Yoshiaki and Fukutomi, Masao and Asano, Toshihisa},
	month = feb,
	year = {1988},
	pages = {L209},
}

@article{wu_superconductivity_1987,
	title = {Superconductivity at 93 {K} in a new mixed-phase {Y}-{Ba}-{Cu}-{O} compound system at ambient pressure},
	volume = {58},
	copyright = {http://link.aps.org/licenses/aps-default-license},
	issn = {0031-9007},
	url = {https://link.aps.org/doi/10.1103/PhysRevLett.58.908},
	doi = {10.1103/PhysRevLett.58.908},
	language = {en},
	number = {9},
	urldate = {2026-05-27},
	journal = {Physical Review Letters},
	author = {Wu, M. K. and Ashburn, J. R. and Torng, C. J. and Hor, P. H. and Meng, R. L. and Gao, L. and Huang, Z. J. and Wang, Y. Q. and Chu, C. W.},
	month = mar,
	year = {1987},
	pages = {908--910},
}

@misc{zhang_detecting_2026,
	title = {Detecting vortex motion through spatially correlated nonequilibrium noise},
	url = {http://arxiv.org/abs/2605.18941},
	doi = {10.48550/arXiv.2605.18941},
	urldate = {2026-05-25},
	publisher = {arXiv},
	author = {Zhang, Yifan F. and Samajdar, Rhine and Gopalakrishnan, Sarang},
	month = may,
	year = {2026},
	note = {arXiv:2605.18941 [cond-mat.supr-con]},
}

@misc{cheng_qubit_2026,
	title = {Qubit {Noise} {Spectroscopy} of {Superconducting} {Dynamics} in a {Magnetic} {Field}},
	url = {http://arxiv.org/abs/2602.20265},
	doi = {10.48550/arXiv.2602.20265},
	urldate = {2026-05-25},
	publisher = {arXiv},
	author = {Cheng, Jiajie and Kim, Jaewon and Diessel, Oriana K. and Zu, Chong and Chatterjee, Shubhayu},
	month = mar,
	year = {2026},
	note = {arXiv:2602.20265 [cond-mat.supr-con]},
}

@misc{noauthor_see_nodate,
	title = {See supplementary information},
	shorttitle = {supp},
}

\textbf{Data availability:}
The data that support the findings of this study are available from the corresponding author upon reasonable request.

\textbf{Code availability:}
The code related to the data analysis of this study is available from the corresponding author upon reasonable request.

\begin{acknowledgments}
We gratefully acknowledge helpful conversations with Apoorv Jindal, Faranak Bahrami, Yen-Chen Tsui, Xiaomeng Cui, and Jeff Thompson. This work was supported by the Gordon and Betty Moore Foundation (GBMF12237, DOI 10.37807), the National Science Foundation (Grant No. NSF PHY-2514890), the Princeton Catalysis Initiative, and the Intelligence Community Postdoctoral Research Fellowship Program by the Oak Ridge Institute for Science and Education (ORISE) through an interagency agreement between the US Department of Energy and the Office of the Director of National Intelligence
(ODNI) (Z.K.). The work at Brookhaven National Laboratory was supported by the US Department of Energy, Office of Basic Energy Sciences, Materials Sciences and Engineering Division, under contract no. DE-SC0012704. P.K. acknowledges support from AFOSR (FA9550-25-1-0019).

\end{acknowledgments}

\textbf{Author contribution:}
K.-H.C. and Z.K. prepared the samples, designed and built the experimental setup, carried out the experiments, collected and analyzed the data. K.-H.C. and Z.K. constructed the noise models with inputs from R.S., Y.F.Z., D.A.H., S.G., P.K., and N.P.d.L. H.W. performed isotopically purified growth of diamond samples. G.G. grew the BSCCO. K.-H.C., Z.K., and N.P.d.L. wrote the manuscript with input from all co-authors.

\textbf{Competing interests:} The authors declare no competing interests. 

\textbf{Correspondence and requests to materials} should be addressed to N. P. de Leon.

\begin{figure*}[ht]
	\centering
	\includegraphics[width=180mm]{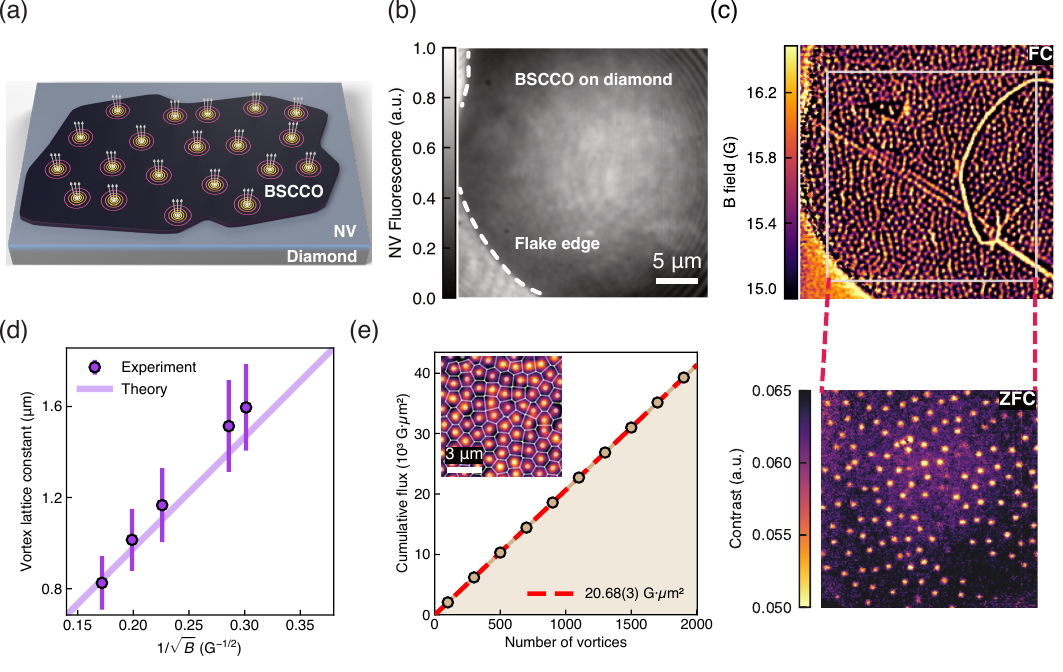}
	\caption{\textbf{Static magnetic field imaging and quantitative analysis of superconducting vortices in BSCCO.}
    \textbf{a}, We study vortex dynamics in BSCCO with NV centers in diamond.
    \textbf{b}, Fluorescence image of NV ensemble with a BSCCO flake exfoliated onto a diamond.
    \textbf{c}, (top) DC magnetic field map taken at 20 K after field-cooling at $\sim$16~G applied field. The magnetic field map reveals the presence of superconducting vortices as well as defects in the material that are not seen in the fluorescence image. FC: field cooled. (bottom) ODMR contrast map taken at 20 K after the sample was zero-field cooled. The vortices inhomogenously broaden the ODMR signal, reducing contrast. The density of the vortices agrees with the Earth field. ZFC: zero-field cooled. 
    \textbf{d}, The inter-vortex spacing is measured as a function of the external applied field at 60 K (red dots) in the FC condition and compared to the predicted Abrikosov vortex lattice constant from Ginzburg-Landau (GL) theory. Insets: Magnetic field maps at the indicated applied fields.
    \textbf{e}, The cumulative flux plot. The slope of the plot is the flux associated with each region that contains one superconducting vortex. The slope agrees with the value of a single flux quantum $\Phi_0=\frac{2\pi\hbar}{q}$. The regions are determined from the Voronoi diagram of superconducting vortices where the center points of the diagram are taken to be the fitted centroid positions of each superconducting vortex in the magnetic field map (inset).
    $T_c=86.4$~K (screening midpoint) for this sample.
    }
	\label{fig:vortex_img}
\end{figure*}

\begin{figure*}[ht]
	\centering
	\includegraphics[width=136mm]{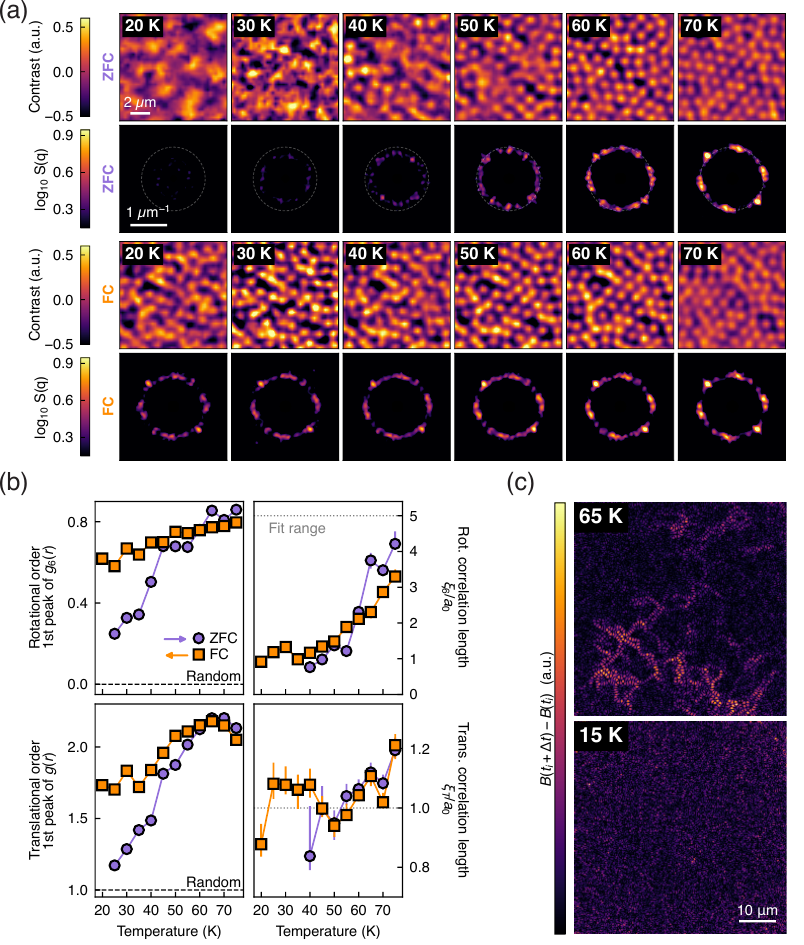}
    \caption{\textbf{Thermally activated vortex lattice ordering and flux creep.} 
    \textbf{a}, Magnetic field contrast maps taken at different temperatures and their corresponding structure factors (ZFC: zero-field-cooled, FC: field-cooled). The sixfold symmetry that appears above 60\;K indicates that the vortices are ordered at higher temperature and are subject to pinning at lower temperatures. The dotted rings in the ZFC structure factor maps show the radius corresponds to the high-temperature radius, which is inversely proportional to the vortex lattice constant $a_0=(2\Phi_0/\sqrt3\,\bar B_{\text{applied}})^{1/2}$.
    \textbf{b}, The left column shows the height of the first peak of $g_6(r)$ (top) and $g(r)$ (bottom), i.e. the order one lattice site away. The right column shows the rotational and translational correlation lengths $\xi_6$ and $\xi_T$, normalize by the expected vortex lattice constant $a_0$. 
    \textbf{c}, Difference maps of magnetic field taken at two temperatures. Difference maps are constructed by measuring two subsequent magnetic field images with time separation $\Delta t \approx$ 30\; minutes and subtracting. The bright regions indicate where the difference between two frames is large, showing that superconducting vortices reorganize more at 65\;K compared to 15\;K. 
    $T_c=86.4$~K (screening midpoint) for this sample.
    }
	\label{fig:vortex_analysis}
\end{figure*}

\pagebreak
\clearpage

\widetext
\begin{center}

\end{center}

\setcounter{secnumdepth}{3}
\setcounter{equation}{0}
\setcounter{figure}{0}
\setcounter{table}{0}
\setcounter{page}{1}
\makeatletter
\renewcommand{\theequation}{S\arabic{equation}}
\setcounter{page}{1}
\textbf{\LARGE Methods}

\section{Experimental setup details} \label{exptdetails}

The diamond sample we use in \cref{fig:vortex_img} and \cref{fig:vortex_analysis} was implanted with a nitrogen ion energy of 100\;keV, resulting in NV centers approximately 120\;nm from the surface. The BSCCO flake has $T_c=86.4$~K. In \cref{fig:vortex_noise} and \cref{fig:sc_fluctuation}, the diamond was implanted with a nitrogen ion energy of 85\;keV, resulting in NV centers approximately 100\;nm from the surface. The BSCCO flake has $T_c=95.4$~K [Methods \cref{sec:methods_temperatures}]. NV center measurements are performed in a home-built setup that include a wide-field green laser illumination path, a wide-field orange laser illumination path for NV center charge state readout, a wide-field red laser illumination path for spin-to-charge conversion (SCC), and an imaging path. The sample is mounted in a closed-cycle cryostat (Montana Instrument S100), optically interfaced through a 100x, NA = 0.9 objective. The wide-field green laser used for imaging of the NV centers and wide-field spin measurements is provided by a 532\;nm diode-pumped solid state laser (Coherent Genesis STM CX-5000), modulated by an acousto-optic moodulator (AOM) (Isomet M1205-P80L-1) in a double-pass configuration. 
The laser power (as measured before the objective lens) used was approximately 30\;mW over a 20\;\textmu m $\times$ 20\;\textmu m area for the wide-field experiments.
The readout path is separated from the excitation by a dichroic mirror (Semrock FF647-SDi01). The NV center fluorescence is filtered to have a pass band of 650 to 800 nm and then imaged onto an EMCCD camera (Nuvu HNu-512). All the wide-field green experiments were done with the EMCCD operating in the conventional CCD mode with no gain. For the wide-field green spin experiments, the camera is exposed to the NV center fluorescence for multiple iterations per frame and read out periodically. The length for each exposure is chosen empirically based on the optical intensity of the excitation laser and the laser duty cycle to prevent the camera from being over-exposed.  

Microwave pulses are generated using a Rohde and Schwarz signal generator (SMATE200A), amplified (Mini-Circuits ZHL-16W-43S+), and sent to a homemade microwave printed circuit board near the sample. IQ phase modulation is achieved using an arbitrary waveform generator (AWG) (Keysight 33622A) that modulates the different quadratures of the signal generator. 

\section{Experiment details}
\label{sec:methods_expt_details}

Here, we explain the experimental procedures of the experiments outlined in the main text in this section. The static field mapping is done using wide-field NV excitation and readout, where we excite the NV centers globally with a single green laser for spin readout and re-initialization, and the fluorescence is collected onto the EMCCD (similar configuration as the setup outlined in \cite{cheng_massively_2025}). To extract the B field strength, we obtain the ODMR spectrum of each pixel and fit the data to a Lorentzian function to extract the spin energy splitting, which is related to the magnetic field via $\Delta f = 2\gamma B$, where $\gamma=2.8$ MHz/G is the gyromagnetic ratio of NV centers. Additionally, in the ZFC data, we plot the ODMR contrast since it indicates the inhomogeneous broadening of the spectrum due to a nearby vortex that creates a magnetic field gradient. In the static field/vortex ordering analysis outlined in \cref{fig:vortex_analysis}, we first high-pass filter the static field map to flatten out the slow-changing inhomogeneity/gradient in the magnetic field background that is not related to the vortices in order to obtain a map that highlights the vortex position on a flat background for analysis. The structure factor map is obtained from the Fourier transform of the autocorrelation function of the vortex map, where the autocorrelation length is extracted from the fall-off of the autocorrelation function away from $\Delta r=\vec{0}$ by fitting to an exponential function. The difference map in vortex position is obtained by taking the difference between two vortex maps, and the part of the image where the difference is large indicates where the vortex positions change from one time frame to the other. The procedure for the wide-field noise spectroscopy (both $T_1$ and $T_2$) is similar to that outlined earlier for static field map. For the pulsed experiments, the fluorescence signal from multiple rounds of experiments is integrated on one camera frame for a pre-determined number of experiments (Extended Data \cref{fig:SI_pulse_sequence}).

\section{Diamond-BSCCO integration}
\label{sec:methods_integration}
We integrate the BSCCO with the diamond with NV centers using th following configuration: we prepare a diamond that is thinned to below 80\;\textmu m for direct exfoliation of BSCCO onto the diamond chip. Before interfacing the diamond with BSCCO, we clean the diamond surface with piranha solution (sulfuric acid:hydrogen peroxide = 2:1). After cleaning, we exfoliate the BSCCO directly onto the diamond chip using the standard 2D material exfoliation technique with a tape (Extended Data \cref{fig:SI_direct_exfoliation}\textbf{a}). The NV centers integrated in this configuration are imaged through the backside of the diamond chip in the cryostat as shown in Extended Data \cref{fig:SI_direct_exfoliation}\textbf{b}. Additionally, we could estimate the thickness of the flakes from optical contrast, where we have a database of flake thickness measured with atomic-force microscope (AFM). 

\section{Charge state instability of shallow NV centers near BSCCO}
\label{sec:methods_charge_state}
An outstanding issue for interfacing NV centers with other types of materials is the charge state stability of the NV centers in the proximity of different materials. Proximity to other materials could cause charge transfer and change the local electronic band structure, leading to undesirable change of the charge state properties of NV centers\cite{hauf_chemical_2011}. Before we carry out the exepriments, we first characterized the properties of the NV centers when interfaced with BSCCO under various sample configurations to determine the configuration for the sensing experiements. We first directly interface (exfoliated) the BSCCO onto a diamond sample that contains shallow, near-surface NV centers that are formed by nitrogen ion implantation at 3\;keV, which gives a distribution of NV centers around 5 to 10\;nm away from the surface. We characterize the properties of the shallow NV centers under the BSCCO, and the confocal scan of the NV center fluorescence in the NV$^-$ emission band (Extended Data \cref{fig:SI_exfoliate_shallow_NV}\textbf{a}) shows that the fluorescence under the flakes is almost entirely quenched. This points out that BSCCO on diamond surface changes the charge state of the NV centers. To address this issue, we then deposited a layer of 10\;nm thick dielectric spacer on top of the diamond before exfoliating the flakes onto it. This is effective in preserving the charge state of the NV centers in the NV$^-$ state by preventing unwanted charge transfer, and the resulting NV center fluorescence is largely preserved compared to the previous scenario (Extended Data \cref{fig:SI_exfoliate_shallow_NV}\textbf{b}). To check the spin property in this configuration, we measure the ODMR spectra both on and off BSCCO (Extended Data \cref{fig:SI_exfoliate_shallow_NV}\textbf{c}), and the result shows that the spin contrast under BSCCO is also preserved by the dielectric spacer. 

We characterize the coherence time $T_2$ of the NV centers in the presence of the dielectric and compare the result to the coherence time without a dielectric layer for two types of dielectric materials that we have access to via the atomic layer deposition (ALD) tool (Al$_2$O$_3$ and HfO$_2$) (Extended Data~\cref{fig:SI_dielectric_T2}). Extended Data \cref{fig:SI_dielectric_T2}\textbf{a} shows the sample configuration for this experiment, which is the same configuration as that shown in Extended Data \cref{fig:SI_direct_exfoliation}. In Extended Data~\cref{fig:SI_dielectric_T2}\textbf{b, c, d}, the "No ALD" label means that the data is taken before we deposit a dielectric layer, the "With ALD" label refers to the data taken with a dielectric layer on the diamond surface, and the "Post-HF" label means that we measure the NV coherence time after we dip the sample in hydrofluoric acid (HF) to remove the dielectric. The characterization was done on three separate samples, all with shallow NV centers that are formed by 3\;keV ion implantation followed by high-temperature activation anneal and an oxygen gas anneal for proper surface termination \cite{sangtawesin_origins_2019}. Extended Data \cref{fig:SI_dielectric_T2}\textbf{b, c, d} show that the coherence time $T_2$ is reduced from above 5\;\textmu s in the absence of dielectric to around 3\;\textmu s in the presence of a dielectric layer for all three samples and two types of dielectric materials. This indicates that even though shallow NV centers are compatible with BSCCO provided that there is a thin layer of dielectric material to prevent charge transfer that would alter the charge state of the NV centers and quench the NV fluorescence, there is a penalty in the coherence time. Therefore, all the experiments in this work except for the ones presented in this section are done with BSCCO directly interfaced with diamond containing deeper NV centers (sample parameters detailed in Experimental setup details).

\section{Temperatures}
\label{sec:methods_temperatures}
We call one measured number per sample $T_c$. For the sample of \cref{fig:vortex_img,fig:vortex_analysis}, $T_c=86.4$~K is the midpoint of Meissner screening, the temperature at which the zero-field ODMR linewidth between vortices is halfway between its normal-state and superconducting values [Methods \cref{sec:methods_sample_change}]. For the sample of \cref{fig:vortex_noise,fig:sc_fluctuation}, $T_c=95.39$~K is the midpoint of Meissner screening as well. Every other temperature in this work is either measured by a different method or is a parameter of a noise model; these are listed in \cref{tab:temperatures}.

\begin{table}[h]
\centering\small
\begin{tabular}{@{}lllp{0.36\textwidth}@{}}
\toprule
symbol & value & origin & meaning \\
\midrule
$T_c$ (\cref{fig:vortex_img,fig:vortex_analysis}) & 86.4~K & measured & screening midpoint, 0~G \\
$T_c$ (\cref{fig:vortex_noise,fig:sc_fluctuation}) & $95.39$~K & measured & screening midpoint, 0~G \\
$T_c(B)$ & 96.75~K (0~G), 94.50~K (90.9~G) & measured & end of microwave-drive screening (\cref{fig:summary}\textbf{b}, black squares) \\
\midrule
$T_{m0}$ & $94.06\pm0.18$~K & fitted & zero-field end of $T^*(B)$ \\
$T_U$ & $95.7\pm0.6$~K & fitted & where the barrier of the free field-induced vortices vanishes \\
$T_{\text{BKT}}$ & $91.4\pm0.5$~K & fitted & onset of thermally unbound vortex--antivortex pairs \\
$T_{\text{MF}}$ & $114\pm11$~K & fitted & linear extrapolation of the bare stiffness to zero; not a transition \\
$T^*(B)$ & 88.5--69.5~K (13--129~G) & fitted line & solid-to-liquid line, where $\Gamma_2$ drops \\
$T_x(B)$ & --- & model & where $1/\tau_{\text{SC}}=\omega$, the peak of $\Gamma_1^{\text{SC}}$ \\
\bottomrule
\end{tabular}
\caption{Temperatures used in this work. Measured temperatures are from zero-field and in-field ODMR; fitted temperatures are parameters of the joint fit (\cref{tab:SI_fit_params}).}
\label{tab:temperatures}
\end{table}

The fitted temperatures agree with the measured ones. $T_U$ equals $T_c$ within its error. $T_{m0}$ lies 1.3~K below $T_c$, so the melting line ends just below the superconducting transition, as in Ref.~\cite{zeldov_thermodynamic_1995}, and $T_{\text{BKT}}/T_c=0.96$.

\section{Pair and orientational correlation functions}
\label{si:corr_functions}

We quantify the order of the vortex lattice with the pair-correlation function $g(r)$ and the orientational correlation function $g_6(r)$. We locate the vortices $\mathbf r_j$ in each field map and express all distances in units of the
triangular-lattice spacing at the mean field $\bar B_z$ of the window, $a_0=(2\Phi_0/\sqrt3\,\bar B_z)^{1/2}$, where $\Phi_0$ is the flux quantum.

\paragraph{Pair-correlation function.}
$g(r)$ is the vortex density at distance $r$ from a vortex, normalised by the
mean density $\rho$:
\begin{equation}
  g(r) = \frac{1}{N_c\,\rho}\sum_{i=1}^{N_c}
         \frac{\#\{\,j : r \le r_{ij} < r+\mathrm dr\,\}}{2\pi r\,\mathrm dr\,f_i(r)},
  \qquad r_{ij}=|\mathbf r_j-\mathbf r_i| ,
  \label{eq:g}
\end{equation}
where the sum runs over the $N_c$ vortices at least $5a_0$ from the window edge, and $f_i(r)$ corrects for the disk cut out around the pinned flux spot ($f_i=1$ elsewhere). $g(r)=1$ for random points; for a lattice it peaks at the neighbour shells ($r\approx a_0,\sqrt3a_0,2a_0,\dots$), and the decay of these peaks with $r$ measures the translational order.

\paragraph{Orientational correlation function.}
The local orientational order of vortex $j$ is
\begin{equation}
  \psi_6(j) = \frac{1}{N_j}\sum_{k=1}^{N_j} e^{\,6i\theta_{jk}},
  \label{eq:psi6}
\end{equation}
where the sum runs over the $N_j$ Delaunay neighbours of $j$ and $\theta_{jk}$ is the bond angle. $|\psi_6|=1$ for a perfect hexagon, and $\arg\psi_6/6$ is the local lattice orientation. $g_6(r)$ compares $\psi_6$ of two vortices a distance $r$ apart,
\begin{equation}
  g_6(r) = \frac{\big\langle \mathrm{Re}\!\left[\psi_6^*(i)\,\psi_6(j)\right]\big\rangle_{r\le r_{ij}<r+\mathrm dr}}
                {\big\langle |\psi_6|^2 \big\rangle},
  \label{eq:g6}
\end{equation}
where the numerator averages over pairs in the ring and the denominator over all vortices in the window. $g_6=1$ for aligned and $0$ for unrelated orientations, so $g_6(r)$ measures the orientational order.

\paragraph{Correlation lengths.}
We take the height of each neighbour-shell peak of $g(r)-1$ and $g_6(r)$ (maximum of the three-bin running mean in the windows $0.7$--$1.4$, $1.4$--$2.3$, $2.3$--$3.2$, $3.2$--$4.1$ and $4.1$--$5.0\,a_0$) and fit the five heights with
\begin{equation}
  h(r) = A\,e^{-r/\xi},
  \label{eq:env}
\end{equation}
giving the translational correlation length $\xi_T$ and the rotational correlation length $\xi_6$.

\paragraph{Interpretation.}
$\xi_T$ is the distance over which positional order persists, and $\xi_6$ the typical size of an orientational domain. In a crystal both exceed the window; in a hexatic or polycrystalline lattice, dislocations limit $\xi_T$ while
$\xi_6\gg\xi_T$; in a liquid or glass both are of order $a_0$. Since the fit covers only $r\le5a_0$, $\xi\gtrsim5a_0$ is a lower bound, and errors in the vortex positions lower the peaks, so $\xi_T$ is also a lower bound. Because $A$ is free, $\xi$ measures how fast the order decays, not its strength at one lattice site (the first-peak heights in \cref{fig:vortex_analysis}\textbf{b}). A growing $\xi_6$ at $\xi_T\approx a_0$ therefore indicates growing orientational domains with short-range positional order.

\section{Model: caged vortex hopping}
\label{sec:methods_hop_model}

Here, we detail the interacting flux creep model that we use to fit to the data in \cref{fig:vortex_noise}. We consider each vortex as sitting in a potential well given by a pinning site~\cite{chudnovsky_pinning_1990}(\cref{fig:SI_energy_landscape}). Anderson described the thermally activated motion of vortices as an Arhennius activation process~\cite{anderson_hard_1964}:
\begin{equation}
    \Gamma_{\text{hop}}=\Gamma_0\exp\left(\frac{-U(B,T)}{k_BT}\right),
\end{equation}
where $\Gamma_0\lesssim$10$^{10}$\;Hz is an attempt frequency, and $U(B,T)$ is the pinning potential energy. The scaling of pinning potential energy with temperature can be directly measured for bulk crystals using transport measurements as the current-independent resistivity is caused by dissipation induced by the motion of depinned vortices~\cite{kucera_magnetic-field_1992, palstra_dissipative_1990}, giving $U(B,T)=U_0(B)(1-T/T_c)$. In our fit the temperature at which the barrier vanishes is a free parameter, $T_{m0}$. 
In our model, all magnetic field dependence comes from interactions between vortices that perturb the bare pinning energy landscape. We treat each vortex as a London vortex threading a film of thickness $d_f$, with magnetic field at height $z$ above the film given by
\begin{equation}
    b_z(q,z)=\Phi_0\,e^{-qz}\,\mathcal{T}(q),\qquad
    \mathcal{T}(q)=\frac{1}{\lambda^2Q\,[Q+q\coth(Qd_f/2)]},\qquad Q=\sqrt{q^2+\lambda^{-2}},
    \label{eq:screening}
\end{equation}
where $\mathcal{T}(q)$ is the screening factor of the film and $\lambda(T)=\lambda_0/\sqrt{1-(T/T_{m0})^4}$ is the London penetration depth, evaluated with the fitted $T_{m0}$, which lies 1.3~K below $T_c$. For $d_f\ll\lambda$, $\mathcal{T}(q)\to1/(1+q\Lambda)$, the Pearl form with Pearl length $\Lambda=2\lambda^2/d_f$. The interaction between two vortices then takes the form
\begin{equation}
    V(q)=\frac{\Phi_0^2}{\mu_0\lambda^2Q^2}\left[d_f+\frac{2\,\mathcal{T}(q)}{q}\right]e^{-2\xi^2q^2},
\end{equation}
where the first term is the bulk interaction of two vortex lines of length $d_f$, the second accounts for the field leaking out through the two surfaces, and the coherence length $\xi$ cuts the interaction off inside the vortex core. In real space, for separations $r\gg\xi$,
\begin{equation}
    V(r)=\frac{\Phi_0^2\,d_f}{2\pi\mu_0\lambda^2}\,K_0\!\left(\frac{r}{\lambda}\right)
    +\frac{\Phi_0^2}{\pi\mu_0\lambda^2}\int_0^\infty dq\;\frac{J_0(qr)\,\mathcal{T}(q)}{Q^2},
\end{equation}
where $K_0$ and $J_0$ are Bessel functions. The effective confinement for a single vortex at the origin in a triangular lattice is modeled as a harmonic oscillator with spring constant given by
\begin{equation}
    K_{\text{cage}}=\frac{1}{2}\sum_{j\neq0}\nabla^2V(r_j)=\frac{1}{2}\left[\int\!\frac{d^2q}{(2\pi)^2}\,q^2V(q)-n_v\sum_{G\neq0}G^2V(G)\right],
    \label{eq:kcage}
\end{equation}
which sums over all vortices at separations $r_j$, where $n_v=B/\Phi_0$ is the number of vortices per area, $a=\sqrt{2/(\sqrt{3}\,n_v)}$ is the vortex spacing, and $G$ are the reciprocal lattice vectors. Equivalently, in real space,
\begin{equation}
    K_{\text{cage}}(B,T)=\frac{\Phi_0^2}{4\pi\mu_0\lambda^4}\sum_{j\neq0}\left[d_f\,K_0\!\left(\frac{r_j}{\lambda}\right)
    -2\lambda^2\int_0^\infty dq\;\frac{q^2J_0(qr_j)\,\mathcal{T}(q)}{Q^2}\right].
\end{equation}
The cage stiffens with field as the vortices move closer, and softens towards $T_{m0}$ as $\lambda(T)$ grows. The same $K_{\text{cage}}$ sets both the hopping barrier and the restoring force of the viscous jitter. This stiffness modifies the bare pinning landscape in two ways: first, it increases the energy for a single vortex to hop to a position $d$ by
\begin{equation}
    \epsilon_c=\frac{1}{2}K_{\text{cage}}d^2,
\end{equation}
second, it tilts the flat landscape between pinning wells, such that halfway between pinning sites the cage adds energy $\epsilon_c/4$ (see the schematic in Extended Data \cref{fig:SI_energy_landscape}). These two contributions modify the hopping rate of a single vortex between different sites. We treat the general case by examining the hopping rates between sites A and B, where A is an equilibrium position and B is displaced by $d$. Without interactions, hopping between A and B happen at the same rate $\tilde{\Gamma}_{AB}=\tilde{\Gamma}_{BA}=\Gamma_0 e^{-U/k_BT}$. The interactions cause an asymmetry such that
\begin{equation}
    \Gamma_{AB}=\Gamma_0 e^{-(U+\epsilon_c/4)/k_BT},\;\;\;\Gamma_{BA}=\Gamma_0 e^{-(U-3\epsilon_c/4)/k_BT}.
\end{equation}
The total hopping rate is given by the sum of these two terms
\begin{equation}
    \Gamma_{\text{hop}}=\Gamma_0 e^{-U(1-T/T_{m0})/k_BT}e^{y/4}\cosh(y/2),
\end{equation}
where $y=\epsilon_c/k_BT$. 
We treat this hopping as a random telegraph process, which gives noise spectrum for a single pinning energy as
\begin{equation}
S(\Omega)\propto\frac{2\Gamma_{\text{hop}}}{\Gamma_{\text{hop}}^2+\Omega^2}.
\end{equation}
In a realistic sample, the energy of each pinning site is not the same. We model the distribution of pinning energies as positive, one-sided with a finite minimum, satisfied by a log-normal distribution. The noise spectrum is then 
\begin{equation}
S(\Omega)= A(B,T)\int_{U_{\text{min}}}^\infty dU'f(U')\frac{2\Gamma_{\text{hop}}(U')}{\Gamma_{\text{hop}}(U')^2+\Omega^2}, 
\end{equation}
where $f(U')$ is the log-normal distribution and $A(B,T)$ is the total amplitude of the noise spectrum. The moving vortices produce magnetic noise at the NV centers given by the lateral displacement and the gradient of the vortex magnetic field at the location of the NV center. The amplitude $A(B,T)$ follows a sum rule, and is given by the number of vortices sampled, their net mean displacement, the magnetic field gradients they produce at the NV center, and the effect of the inter-vortex interactions on the vortex displacement:
\begin{equation}
    A(B,T)=C\;n_v(B)\;d^2\;I_{\Lambda}(T)\;T\;F_{\text{occ}}(B,T),
\end{equation}
where $C$ is a scale constant, 
$I_{\Lambda}(T)=\int_0^\infty dk\,k^3e^{-2kz_0}\,|\mathcal{T}(k)|^2$, with $\mathcal{T}$ the screening factor of the film in \cref{eq:screening}, is the squared gradient of the vortex field at the sensor distance $z_0$, and $F_{\text{occ}}(B,T)=\text{sech}^2(y/2)$ is the occupation fraction, a modification to the telegraph noise power that comes from the different probability of a vortex sitting at site A versus site B. The data in \cref{fig:vortex_noise} are fit to this model. The fit parameters are the attempt frequency $\Gamma_0/2\pi$, the median pinning energy $U_0$, the average vortex displacement $d$, the temperature $T_{m0}$ at which the barrier and $\lambda(T)$ vanish, amplitude scale, and, for $\Gamma_2$ only, the spread in pinning energies $\sigma_U$ and its lower cutoff $U_{\min}$. The penetration depth $\lambda_0=200$~nm, film thickness $d_f=500$~nm and NV standoff $z_0=100$~nm are held fixed at physically reasonable values that we measured and estimated. $\Gamma_1$ and $\Gamma_2$ at all fields are fit jointly, together with the viscous jitter and the supercurrent fluctuation, resulting in $U_0=624$~K, $\Gamma_0/2\pi=1.6\times10^9$~Hz, $d=6.2$~nm
, which are consistent with prior studies~\cite{palstra_dissipative_1990, anderson_hard_1964}. Temperature and field dependent spectra from the model is shown in Extended Data \cref{fig:SI_hop_model_spectra}.

\section{Model: thermally driven viscous jitter}
\label{sec:methods_vj_model}
In this section, we describe the noise model for thermally driven viscous jitter of the superconducting vortices in the vortex solid/glass phase that we observe in the NV center $\Gamma_2$ band. In this model, we consider the case where every vortex sits in the potential formed by the whole vortex lattice, which is the same $K_{\text{cage}}$ that we derived in the previous section. Since there is no external drive to the system, here we assume that the source of the driving force comes from thermal energy, and vortices experience a drag caused by the motion of the normal vortex core in a superconductor~\cite{bardeen_theory_1965}. 

We treat each vortex as a straight line of length $d_f$ through the film, overdamped in a harmonic potential of stiffness $k$. Its in-plane displacement $u$ along each direction obeys the Langevin equation
\begin{equation}
    \eta d_f\,\dot{u}=-k\,u+\zeta(t),\qquad \langle\zeta(t)\zeta(t')\rangle=2\eta d_f k_BT\,\delta(t-t'),
\end{equation}
where $\eta$ is the drag per unit length and $\zeta$ is the thermal force \cite{gittleman_radio-frequency_1966}. The displacement then has the correlation
\begin{equation}
    \langle u(t)u(0)\rangle=\frac{k_BT}{k}\,e^{-\Gamma_c|t|},\qquad \Gamma_c=\frac{k}{\eta d_f},
\end{equation}
a Lorentzian spectrum with corner frequency $\Gamma_c/2\pi$. We take the drag to be a multiple of the Bardeen--Stephen drag, $\eta=c\,\eta_{\text{BS}}$ with $\eta_{\text{BS}}=\Phi_0B_{c2}/\rho_n$, where $B_{c2}$ is the upper critical field, $\rho_n$ is the normal-state resistivity, and $c$ is a fit parameter. The spring is a fraction of the lattice cage that stiffens on cooling,
\begin{equation}
    k(B,T)=\varphi\,K_{\text{cage}}(B,T)\,\frac{\tau}{\tau^*(B)},\qquad \tau=1-\frac{T}{T_c},\quad \tau^*=1-\frac{T^*(B)}{T_c},
\end{equation}
where $K_{\text{cage}}$ is given by \cref{eq:kcage}, $T_c=95.39$~K is the measured transition temperature [Methods \cref{sec:methods_temperatures}], $\varphi$ is the fraction of the cage a vortex feels at the solidification temperature $T^*(B)$, and the spring stiffens as $\tau/\tau^*$.

A displacement $u$ of a vortex shifts the NV transition frequency by $u\,\partial f/\partial u$, with the field gradient obtained from \cref{eq:screening} at the standoff $z_0$. Summing over all vortices of the lattice gives $g_2=\sum_{\text{vortices}}\sum_{x,y}(\partial f/\partial u)^2$, averaged over NV positions in the unit cell and over the four NV orientations. The Hahn echo then decays as $e^{-\chi(t)}$ with
\begin{equation}
    \chi(t)=(2\pi)^2\,g_2\,\frac{k_BT}{k}\,\frac{h(\Gamma_ct)}{\Gamma_c^2},\qquad h(x)=x-3+4e^{-x/2}-e^{-x}.
\end{equation}
Here $h$ follows from the exponential correlation of each vortex's displacement, $\langle u(t)u(0)\rangle=(k_BT/k)\,e^{-\Gamma_c|t|}$, filtered by the Hahn echo. Since $\Gamma_ct\gg1$ in our data, $h\simeq\Gamma_ct$ and the echo decays exponentially at $\Gamma_2=(2\pi)^2g_2k_BT\,\eta d_f/k^2$.

For our parameters $\Gamma_c/2\pi$ lies in the MHz range, well above the echo band, so the noise is white and
\begin{equation}
    \Gamma_2^{\text{jitter}}\simeq(2\pi)^2\,g_2\,\frac{k_BT\,\eta\,d_f}{k^2}\,C(T-T^*),\qquad
    C(x)=\frac{1}{1+e^{x/w}},\qquad
    T^*(B)=T_{m0}\left[1-\left(\frac{B}{B_0}\right)^{1/\alpha}\right],
\end{equation}
where $C$ switches the viscous jitter off above $T^*$ over a width $w$ smaller than our temperature steps and $\alpha=1.55$ is the exponent of the melting line of Bi$_2$Sr$_2$CaCu$_2$O$_{8+\delta}$~\cite{zeldov_thermodynamic_1995}, and the fitted parameters agree closely with that in the literature. At the NV transition frequency, $\omega\gg\Gamma_c$, the spectrum falls as $k_BT/(\eta d_f\omega^2)$, so the viscous jitter contributes negligibly to $\Gamma_1$. The viscous jitter adds to the hopping term in $\Gamma_2$ and is fit jointly with it, with three free parameters: $\varphi$, $c$ and $B_0$. The fit gives $\varphi=0.65$, $c\approx41$ (range 31--55) and $B_0\approx1044$~G. Temperature and field dependent spectra can be found in Extended Data \cref{fig:SI_viscous_jitter_model_spectra}.

\section{Model: supercurrent fluctuation}
\label{sec:methods_sc_model}
Here, we detail the supercurrent fluctuation model. Near $T_c$, the film carries thermal supercurrents, which persist until a free vortex crosses their path and slips the phase of the order parameter by $2\pi$. The supercurrent correlation time is set by the number of free vortices in the system and how fast they move. The relaxing currents produce magnetic noise which the NV center senses at its transition frequency $\omega$.

We treat the film as a superfluid inductance in series with the resistance of moving vortices. The superfluid contributes a kinetic inductivity $\mu_0\lambda^2$, where $\lambda$ is the London penetration depth, and a density $n_v$ of mobile vortices, each with drag coefficient $\eta$ per unit length, giving the flux-flow resistivity $\rho_v=n_v\Phi_0^2/\eta$~\cite{bardeen_theory_1965}. Then the supercurrent correlation time is $\tau_{\text{SC}}=\mu_0\lambda^2$/$\rho_v$, and the film conductivity is~\cite{halperin_resistive_1979,coffey_unified_1991}
\begin{equation}
    \sigma(\omega)=\frac{1}{\rho_v-i\omega\mu_0\lambda^2},\qquad
    \text{Re}\,\sigma(\omega)=\frac{1}{\omega\mu_0\lambda^2}\,\frac{y}{1+y^2},\qquad
\end{equation}
where $y=1/{(\tau_{\text{SC}}\omega)}$ is the normalized decay rate.
By the fluctuation--dissipation theorem the magnetic noise at the NV center is $\Gamma_1 \propto k_BT\,\text{Re}\,\sigma(\omega)$, giving
\begin{equation}
    \Gamma_1^{\text{SC}}=A(T)\,\frac{y}{1+y^2},\qquad A(T)=K\,\frac{k_BT}{\mu_0\lambda^2(T)\,\omega},
    \label{eq:sc_lineshape}
\end{equation}
where $K$ is a geometry factor set by the NV standoff $z_0$ and the film thickness $d_f$. When $y=1$, the noise reaches its maximum value $A/2$. Slower relaxation times produce noise below $\omega$, while faster relaxation times spread noise over a band much wider than $\omega$, producing a peak.

The stiffness $1/\lambda^2$ in \cref{eq:sc_lineshape} is the one that carries the fluctuating currents before the vortices relax them. In the Kosterlitz--Thouless description of a superconducting film this is the bare superfluid stiffness~\cite{halperin_resistive_1979}. It is set by electron pairing alone, falls linearly with temperature, and extrapolates linearly to zero at $T_{\text{MF}}$. Free vortices destroy phase coherence at a lower temperature, so $T_{\text{MF}}$ lies above the observed transition. At $T_{\text{BKT}}$ the stiffness of a two-dimensional sheet takes the universal value $k_BT_{\text{BKT}}=\pi n_s\hbar^2/8m$~\cite{nelson_universal_1977,halperin_resistive_1979}. The noise amplitude is then
\begin{equation}
    A(T)=A_{\text{BKT}}\,\frac{T}{T_{\text{BKT}}}\;\frac{T_{\text{MF}}-T}{T_{\text{MF}}-T_{\text{BKT}}},
    \label{eq:sc_amplitude}
\end{equation}

Since vortices cause the supercurrent phase slips, the correlation time $\tau_{\text{SC}}$ follows from the vortex mobility. Writing the mobility as a diffusion constant, $D=k_BT/\eta$, and evaluating the stiffness at its Kosterlitz--Thouless value~\cite{halperin_resistive_1979}, gives
\begin{equation}
    \frac{1}{\tau_{\text{SC}}}=\frac{n_v\Phi_0^2D}{\mu_0\lambda^2k_BT}\simeq8\pi D\,n_v.
\end{equation}
The supercurrent correlation time is set by the density of mobile vortices and how fast each diffuses. Two kinds of vortices contribute: at zero field, vortex--antivortex pairs unbind above $T_{\text{BKT}}$, and the density of free vortices $n_{\text{BKT}}(T)$ follows the Kosterlitz--Thouless form~\cite{kosterlitz_ordering_1973, halperin_resistive_1979}. At non-zero field, a thermally activated fraction of field-induced vortices contribute when they are mobile~\cite{palstra_dissipative_1990}. The total supercurrent decay rate is then
\begin{equation}
    \frac{1}{\tau_{\text{SC}}} = 8\pi D\left[n_{\text{BKT}}(T)\,\Theta(\tau)+\frac{B}{\Phi_0}\exp\!\left(-\frac{U_{\text{free}}(B,T)}{k_BT}\right)\right]
    \label{eq:sc_rate}
\end{equation}
which is \cref{eq:sc_corr_time} in the main text, with $\Theta$ a step function (no free vortices below $T_{\text{BKT}}$). This rate as a function of temperature and field is shown in~\cref{fig:SI_supercurrent_fluctuations_rate_theory}(b). The activation energy of the field vortices,
\begin{equation}
    U_{\text{free}}(B,T)=U_0\left[1-\left(\frac{T}{T_U}\right)^{4}\right]\quad (T<T_U),\qquad U=0 \text{ above},
    \label{eq:sc_barrier}
\end{equation}
has the two-fluid temperature dependence of the hopping model and vanishes at a single temperature $T_U$, the same at every field, which we fit ($T_U=95.7\pm0.6$~K, equal to $T_c$ within its error). The barrier then has no field dependence, and the field-vortex rate grows in proportion to $B$. The density of free vortices is
\begin{equation}
    n_{\text{BKT}}(T) = n_{\text{BKT}}^0\,e^{-2b/\sqrt{\tau}},\qquad\tau=\frac{T-T_{\text{BKT}}}{T_{\text{BKT}}},
\end{equation}
where $b$ is the Kosterlitz--Thouless constant. In terms of the normalized rate $y$, \cref{eq:sc_rate} is
\begin{equation}
    y=\frac{1}{\tau_{\text{SC}}\,\omega}=e^{L-2b/\sqrt{\tau}}\,\Theta(\tau)+\frac{B}{B_\infty}\,e^{-U_{\text{free}}(B,T)/k_BT},\qquad
    e^L=\frac{8\pi Dn_{\text{BKT}}^0}{\omega},\qquad B_\infty=\frac{\Phi_0\,\omega}{8\pi D},
    \label{eq:sc_normalized_rate}
\end{equation}
where $e^L$ sets the free-vortex rate and $B_\infty$ the field-vortex rate.

This model makes two predictions. First, the peak height depends on field only through the temperature of the crossing while the density of field vortices grows tenfold between 13 and 129~G. Second, the peak moves to lower temperature in field. The supercurrent decay rate crosses the NV center's transition frequency at the temperature $T_x(B)$ where $y=1$. At zero field, $T_x$ lies a few kelvin above $T_{\text{BKT}}$. Above a crossover field $B_c$, where the two terms of \cref{eq:sc_rate} are equal at $T_x$, the field vortices dominate and the peak sits where
\begin{equation}
    \frac{U_{\text{free}}(B,T_x)}{k_BT_x}=\ln\frac{B}{B_\infty},
    \label{eq:sc_T_peak}
\end{equation}
which is plotted in \cref{fig:SI_supercurrent_fluctuations_rate_theory}(a). This model can be tested by plotting the noise, normalized by $A(T)$, against $\log_{10}[1/(\tau_{\text{SC}}\omega)]$: at every field, supercurrent fluctuations should fall on the single curve $y/(1+y^2)$ once the fit fixes the rate and the amplitude [\cref{fig:sc_fluctuation}(e)].

\section{Joint fit: procedure and fitted parameters}
\label{sec:SI_joint_fit}

We fit all noise data at once: 185 $\Gamma_1$ points at six fields (0.5, 13.0, 40.4, 56.7, 90.9 and 129.1~G) and 168 $\Gamma_2$ points at the five nonzero fields, $N=353$ points in total. The three noise sources add as
\begin{equation}
\Gamma_1=\Gamma_1^{\text{hop}}+\Gamma_1^{\text{SC}}+\Gamma_1^{\text{jitter}},\qquad
\Gamma_2=\Gamma_2^{\text{hop}}+\Gamma_2^{\text{jitter}},
\end{equation}
where the superscripts denote vortex hopping, supercurrent fluctuations and viscous jitter; $\Gamma_1$ also includes a small background $F+F'(T-80~\text{K})$, linear in temperature. Vortex hopping is the only source that both probes see at full strength, so its parameters are constrained by $\Gamma_1$ and $\Gamma_2$ together. The viscous jitter sets the $\Gamma_2$ plateau below $T^*$; above its corner frequency the same motion leaves a small tail at the NV transition, $\Gamma_1^{\text{jitter}}\propto k_BT/(\eta d_f\omega_-^2)$, which is zero at 0~G and switched off at $T^*$ by the same cutoff as $\Gamma_2^{\text{jitter}}$. It is at most 9--65~Hz (13.0--129.1~G) and adds no parameter, since it uses the drag $c$, the cutoff width $w$ and $T^*(B)$ of the fit. All parameters are shared by all fields. The field enters only through the vortex density, the cage stiffness, the NV transition frequency and the NV couplings, all of which are computed from $B$. We hold $\lambda_0=200$~nm, $d_f=500$~nm, $z_0=100$~nm, $T_c=95.39$~K (measured) and $\alpha=1.55$ fixed.

In practice, the fit works as follows. For a given set of all 22 parameters, we compute the predicted $\Gamma_1$ at every measured temperature and field by adding the vortex hopping, the supercurrent fluctuations, the viscous-jitter tail and the background. At the same points we compute the predicted $\Gamma_2$ by adding the vortex hopping and the viscous jitter. We then compare every prediction with its measured value and sum the squared differences over all 353 points. Each $\Gamma_1$ difference is weighted by its error bar, and all $\Gamma_2$ differences are weighted equally. All parameters are adjusted together until this sum is smallest. Because one set of parameters must describe both probes at all fields at once, a parameter that is poorly constrained by one data set is pinned down by the other. For example, $\Gamma_1$ alone fixes only the product of the vortex-hopping attempt rate $\Gamma_0$ and the $\Gamma_1$ scale, while $\Gamma_2$, which peaks where the hopping rate crosses the echo band, fixes $\Gamma_0$ itself. We repeat the fit from several starting points to check that the minimum is global, and obtain the $1\sigma$ errors from the covariance matrix at the minimum. The fitted parameters are summarized in \cref{tab:SI_fit_params}. The large value of $c$ could be related to the high density of pinning sites, which provide an additional source of drag on the vortices that is not captured by Barden-Stephen drag~\cite{bardeen_theory_1965}.

\begin{table}[h]
\centering\small
\begin{tabular}{@{}llll@{}}
\toprule
part & parameter & value & meaning \\
\midrule
vortex hopping & $U_0$ & $624\pm51$~K & barrier scale \\
($\Gamma_1$, $\Gamma_2$) & $\Gamma_0/2\pi$ & $1.6\times10^{9}$~Hz & attempt rate \\
 & $T_{m0}$ & $94.06\pm0.18$~K & end of the barrier, of $\lambda(T)$ and of $T^*(B)$ \\
 & $d$ & $6.18\pm0.15$~nm & hop distance \\
 & $\log_{10}\mathcal C_1$ & $8.91\pm0.19$ & scale of $\Gamma_1^{\text{hop}}$ \\
 & $\log_{10}\mathcal C_2$ & $11.93\pm0.03$ & scale of $\Gamma_2^{\text{hop}}$ \\
 & $\sigma_U$ & $0.38\pm0.02$ & width of the barrier distribution ($\Gamma_2$ only) \\
 & $U_{\min}$ & 568~K & lowest barrier ($\Gamma_2$ only) \\
\midrule
viscous jitter & $\varphi$ & $0.65\pm0.09$ & spring at $T^*$, in units of $K_{\text{cage}}$ \\
($\Gamma_2$, $\Gamma_1$ tail) & $c$ & $41\pm12$ & drag, in units of $\eta_{\text{BS}}$ \\
 & $B_0$ & $1044\pm21$~G & field scale of $T^*(B)$ \\
  & $w$ & $0.45\pm0.08$~K & width of the cut at $T^*$ \\
\midrule
supercurrent & $A_{\text{BKT}}$ & $1.02\pm0.04$~kHz & amplitude at $T_{\text{BKT}}$ \\
fluctuations & $T_{\text{BKT}}$ & $91.4\pm0.5$~K & BKT temperature \\
($\Gamma_1$) & $b$, $L$ & $0.60\pm0.17$, $6.9\pm1.2$ & thermal-vortex rate \\
 & $T_{\text{MF}}$ & $114\pm11$~K & mean-field temperature \\
 & $U_0^{\text{SC}}$ & $944\pm53$~K & barrier of the field vortices \\
 & $T_U$ & $95.7\pm0.6$~K & end of that barrier \\
 & $\ln(B_\infty/\text{G})$ & $1.44\pm0.26$ & field-vortex rate \\
\midrule
background & $F$ & $-41\pm3$~Hz & offset of $\Gamma_1$ at 80~K \\
($\Gamma_1$) & $F'$ & $0.83\pm0.30$~Hz/K & slope \\
\bottomrule
\end{tabular}
\caption{Parameters of the joint fit with $1\sigma$ errors.}
\label{tab:SI_fit_params}
\end{table}

\section{Change of sample properties over time}
\label{sec:methods_sample_change}
In this section, we discuss our observation of the change in sample properties over time. At cryogenic temperatures where we carry out all the measurement in this work, we do not observe changes in sample properties, including $T_c$, vortex ordering, and noise behavior, over time. However, one sample that we measured in late 2025 was taken out of the cryostat and stored in liquid nitrogen for $\approx$~7~months, and the sample properties has changed visibly [Extended Data \cref{fig:SI_sample_change}]. In Extended Data \cref{fig:SI_sample_change}\textbf{a} (top row), it is apparent that the vortex configuration imaged from the static field map looks significantly different, which can be directly visualized by counting the number of vortex lattice defects, the vortices that do not have six nearest neighbors, and plotting their spatial distribution. After 10 months, the fraction of lattice defects has gone down from 27\% to 15\%, and the spatial distribution also changes. The bottom row of Extended Data \cref{fig:SI_sample_change}\textbf{a} shows the Fourier transform of the vortex position maps extracted from the vortex image in the top row. The power at the six Bragg peaks that indicates the sixfold symmetry is much stronger 10 months later and does not have the faint glass ring. To further prove the change in vortex structure, Extended Data \cref{fig:SI_sample_change}\textbf{b} shows the orientational correlation $g_6$ for the two maps taken in October, 2025 and one taken in September, 2026. The vortex maps taken in October, 2025 show a low orientational order that decays in five lattice sites, indicating that there exist multiple domains across the image. The map taken in September, 2026, however, shows a 3x higher $g_6$ that barely decays, indicating a long-ranged order. 

To quantify the change in the critical temperature, $T_c$, we measure the Meissner effect with the NV ODMR at zero applied field. By reading the change in NV transition linewidth, we can measure the Meissner effect. Extended Data \cref{fig:SI_sample_change}\textbf{c} shows the measurement of ODMR linewidth as a function of temperature at two different experiment times separated 10 months apart. Here we define $T_c$ to be the mid-point of the magnetic field transition from the normal state into the superconducting state. The $T_c$ of the same sample rose by 1.1~K over 10 months, as can be seen from the shift of the curves.

The experimental conditions for these experiments are identical over the 10 months during which the sample was stored separetely in liquid nitrogen. We believe that the change in sample properties is consistent with a change in oxygen doping in BSCCO. It is well-known that the interstitial oxygen atoms could serve as pinning sites in the material, and losing oxygen would imply a lower defect density, which is consistent with our observation of an improved vortex lattice ordering. Furthermore, we might be in an slightly over-doped regime in September, 2025, and as we lose the dopant over time, $T_c$ could rise since we are getting closer to being optimally doped. This is also consistent with our observation of the increase in $T_c$ over the 10 months. Even though our current experimental capabilities do not allow us to measure the doping level of the microscopic BSCCO crystal, our observation points out that the doping level in BSCCO might be a relevant parameter for the vortices, and could be of interest for future studies.

\section{Alternative models for noise peak near $T_c$.}
\label{sec:methods_alt_models}
Near the critical transition, we observe magnetic noise in the GHz band. We subtract the fitted contribution of flux hopping from this noise in \cref{fig:sc_fluctuation}. The resulting peak in magnetic noise has the following attributes: (1) the peak lies just below $T_c$ at zero field and shifts down by about 10~K in a 129~G field, (2) the peak amplitude does not scale strongly with applied field, and (3) the peak is present at zero field and spatially delocalized. Here we tabulate alternative models to our supercurrent fluctuation model and mark which of these observations each one is consistent with.

\begin{table*}[h!]
\caption{Alternative noise models for the $\Gamma_1$ peak near $T_c$, compared with observations (1)--(3). $\checkmark$: consistent with the observation; $\times$: inconsistent; ---: the model makes no prediction.}
\label{tab:noise_models}
\footnotesize
\begin{tabular}{@{}p{0.27\textwidth}lcccp{0.39\textwidth}@{}}
\toprule
Model & Ref. & (1) & (2) & (3) & Comparison with the data \\
\midrule
Gaussian (Aslamazov--Larkin) fluctuations at $T_c$ & \cite{aslamasov_influence_1968,romare_probing_2026} & $\times$ & $\checkmark$ & $\checkmark$ & Too small; predicted peak is at $T_c$ and does not shift with field. \\
Gaussian fluctuations on both sides of $T_c$ & \cite{cheng_qubit_2026} & $\times$ & $\checkmark$ & $\checkmark$ & Wrong peak shape; predicted peak is at $T_c$ and does not shift with field. \\
Transverse quasiparticle current noise & \cite{chatterjee_single-spin_2022,dolgirev_characterizing_2022} & --- & --- & --- & Suppressed below $T_c$; no peak. \\
Plasmon and Josephson-plasmon noise & \cite{dolgirev_characterizing_2022} & --- & --- & --- & Many orders of magnitude too small. \\
Field-enhanced pairing fluctuations & \cite{cheng_qubit_2026} & $\times$ & $\checkmark$ & $\checkmark$ & Predicted peak stays at $T_c$; the field only adds a small increase in height. \\
Independent vortex diffusion & \cite{cheng_qubit_2026} & --- & $\times$ & $\times$ & Peak observed at zero field; predicts linear growth with $B$. \\
Pinned-vortex resonance, vortex-lattice phonons & \cite{cheng_qubit_2026} & --- & $\times$ & $\times$ & Proportional to vortex density, so absent at zero field; doesn't produce a peak. \\
Vortex--antivortex unbinding, one bilayer per sheet, constant bare stiffness & \cite{curtis_probing_2024} & $\checkmark$ & --- & $\checkmark$ & Predicted peak is too broad; not applicable in field. \\
Quenched vortex--antivortex pairs from rapid cooling & --- & --- & --- & $\checkmark$ & Cooling and warming sweeps show no hysteresis. \\
\bottomrule
\end{tabular}
\end{table*}

\section{Supercurrent relaxation fits without thermal vortices}
\label{sec:SC_field_v_only}
In \cref{eq:sc_rate}, two kinds of vortices relax the supercurrents: free vortices from unbound vortex--antivortex pairs above
$T_{\text{BKT}}$, whose density does not depend on field, and field-induced vortices, whose density is proportional to $B$. To
test whether the first term is needed, we removed it and let the field-induced vortices alone set the supercurrent decay rate,
with a vortex diffusion constant that depends on both temperature and field:
\begin{equation}
    \frac{1}{\tau_{\text{SC}}} = 8\pi D(T,B)\,\frac{B}{\Phi_0}\exp\!\left(-\frac{U_{\text{free}}(B,T)}{k_BT}\right),
    \qquad
    y = \frac{B}{B_\infty}\,\tilde D(T,B)\,e^{-U_{\text{free}}(B,T)/k_BT},
    \label{eq:sc_rate_noBKT}
\end{equation}
with $U_{\text{free}}$ as in \cref{eq:sc_barrier} and $\tilde D = D(T,B)/D_{\text{ref}}$; the normalisation $D_{\text{ref}}$ is
absorbed into $B_\infty$. We tried two forms of $\tilde D$, M1 and M2 below. Each was fitted jointly to $\Gamma_1$ and $\Gamma_2$
at all six fields, with every other part of the model (vortex hopping, viscous jitter, background, and the amplitude $A(T)$)
refitted as in the main fit. For the lowest sweep, $B$ is the residual field, 0.5~G.

\textbf{M1: Bardeen--Stephen diffusion with a field-dependent $T_c$.} In free flux flow $D = k_BT/\eta$, with the
Bardeen--Stephen drag $\eta = \Phi_0 B_{c2}/\rho_n \propto \xi^{-2}$~\cite{bardeen_theory_1965}. Since
$\xi^2 \propto 1/(1-T/T_c)$ near $T_c$, and dropping the slowly varying factor $T$,
\begin{equation}
    \tilde D_{\text{M1}}(T,B) = \frac{1}{1 - T/T_c}.
\end{equation}
Here $T_c$ is held at $T_c(B)$, the measured end of microwave screening at each field, $96.75~\text{K} - 0.0248~\text{K\,G}^{-1}\times B$ [Methods \cref{sec:methods_temperatures}].
The divergence is smoothed: $1-T/T_c$ is replaced by a smooth floor at $\varepsilon = 0.01$, so $\tilde D$ saturates at
$1/\varepsilon$. The vortices become more mobile as $T$ approaches $T_c$. No free parameter is added.

\textbf{M2: flux flow to thermally assisted flux flow.} In the vortex liquid, vortices move by free flux flow when unpinned and
by thermally activated hops over pinning wells otherwise. The interpolation of Coffey and Clem~\cite{coffey_unified_1991} between
the two regimes gives the factor $1/I_0^{2}(U_p/2k_BT)$; we take
\begin{equation}
    \tilde D_{\text{M2}}(T,B) = \frac{1}{1-T/T_D}\;\frac{1}{I_0^{2}\!\left(U_p/2k_BT\right)},\qquad
    U_p = U_{p0}\,(1-T/T_D)^{3/2}\left(\frac{13~\text{G}}{B}\right)^{1/2},
\end{equation}
where $I_0$ is the modified Bessel function and the pinning barrier $U_p$ weakens with field as the vortex spacing shrinks. The
divergence at $T_D$ is smoothed in the same way ($\varepsilon = 0.003$), and $U_p = 0$ above $T_D$. Free parameters: $T_D$ and
$U_{p0}$.

The fits are compared in \cref{tab:noBKT} and Extended Data \cref{fig:SI_no_BKT}. From 13~G up, M1 and M2 fit as well as
\cref{eq:sc_rate}. At 0.5~G they do not: too few field-induced vortices bring the decay rate up to the NV transition frequency
($y = 1$), so their peaks are 3--6 times too low and 1--2~K too high. The 0.5~G peak needs a density of mobile vortices that
does not depend on $B$: the thermally activated free vortices of \cref{eq:sc_rate}.

\begin{table}[h!]
\caption{Joint fits with and without the free-vortex term. $J$ is the minimized sum of the joint fit over all 185 $\Gamma_1$ and
168 $\Gamma_2$ points (lower is better). M1 and M2 drop the free-vortex term ($b$, $L$); $T_{\text{BKT}}$ stays only as the
held reference temperature of $A(T)$. They add the parameters of $\tilde D$ listed.}
\label{tab:noBKT}
\centering
\begin{tabular}{@{}lcccl@{}}
\toprule
 & $J$ & $\Gamma_1$ $\chi^2$ at 0.5~G & free parameters & fitted parameters of $\tilde D$ \\
\midrule
This work, \cref{eq:sc_rate} & 231.7 & 7 & 22 & --- \\
M1: Bardeen--Stephen & 355.7 & 144 & 19 & none \\
M2: flux flow to thermally assisted flux flow & 308.9 & 94 & 21 & $T_D$ 94.2~K, $U_{p0}/k_B$ $5.5\times10^3$~K \\
\bottomrule
\end{tabular}
\end{table}

\newpage

\setcounter{figure}{0}
\renewcommand{\thetable}{\textbf{\arabic{table}}}

\renewcommand{\figurename}{\textbf{Extended Data Fig.}}

\renewcommand{\thefigure}{\textbf{\arabic{figure}}}
\clearpage
\section*{Extended Data}

\begin{figure*}[ht]
	\centering
	\includegraphics[width=150mm]{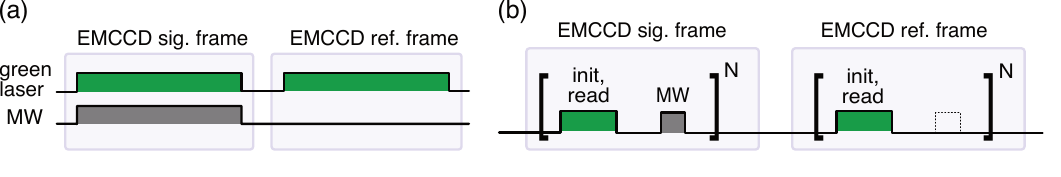}
	\caption{\textbf{Pulse sequence for wide-field CW and pulsed experiment.}
    \textbf{a}, Pulse sequence for wide-field CW experiment with interleaved signal and reference frames.
    \textbf{b}, Pulse sequence for wide-field pulsed experiment where each camera frame contains the fluorescent signal from $N$ repeated experiments.
    }
	\label{fig:SI_pulse_sequence}
\end{figure*}

\begin{figure*}[ht]
	\centering
	\includegraphics[width=170mm]{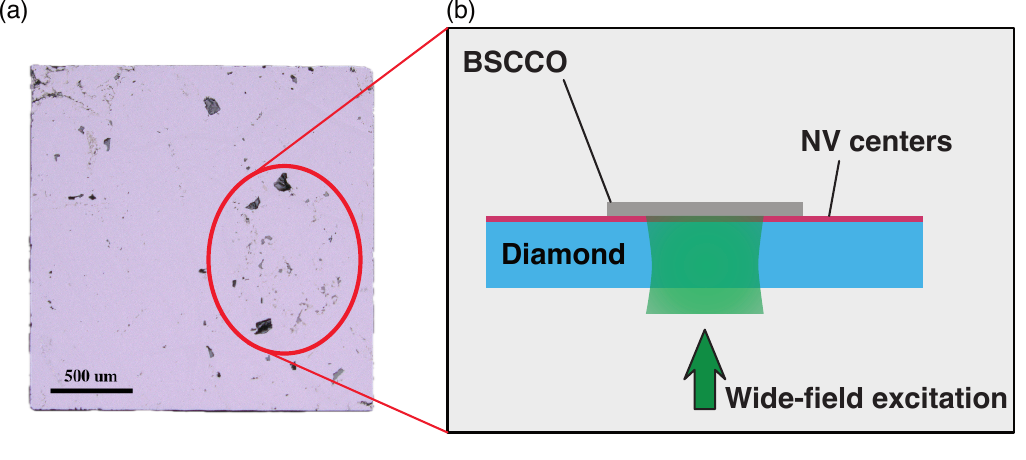}
	\caption{\textbf{Schematics of Diamond-BSCCO integration configuration 1: Direct exfoliation onto diamond chip.}
    \textbf{a}, An optical microscope image showing BSCCO samples directly exfoliated onto a diamond chip.
    \textbf{b}, The sample stack showing the relative position of the diamond, NV centers, BSCCO, and the excitation laser.
    }
	\label{fig:SI_direct_exfoliation}
\end{figure*}

\begin{figure*}[ht]
	\centering
	\includegraphics[width=150mm]{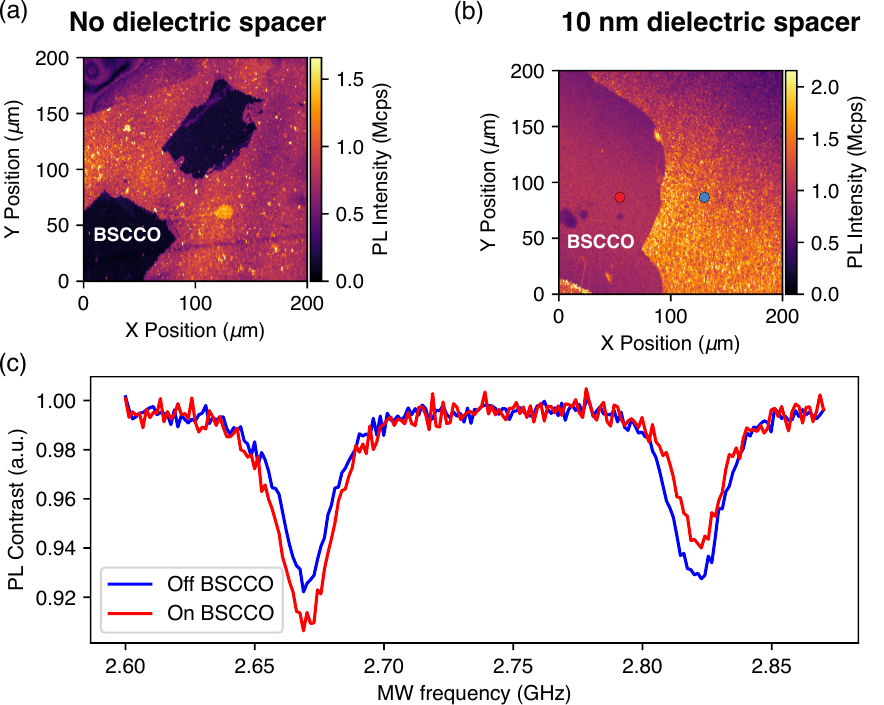}
	\caption{\textbf{Confocal scan of BSCCO flakes directly exfoliated onto diamond with shallow NV centers.} 
    \textbf{a}, The confocal scan of the NV center fluorescence in the NV$^-$ emission band shows that the fluorescence is quenched under the BSCCO flakes, suggesting that the change in surface charge environment causes the NV center charge state to change as well.
    \textbf{b}, After depositing a 10\;nm dielectric spacer to prevent charge transfer, the NV center photoluminescence under the BSCCO is preserved. The red (on BSCCO) and blue (off BSCCO) spots indicate where the ODMR traces in \textbf{c} are taken.
    \textbf{c}, The ODMR traces measured on and off BSCCO. This shows that not only the NV fluorescence is preserved, but the spin contrast on the BSCCO is comparable to that off BSCCO.
    }
	\label{fig:SI_exfoliate_shallow_NV}
\end{figure*}

\begin{figure*}[ht]
	\centering
	\includegraphics[width=120mm]{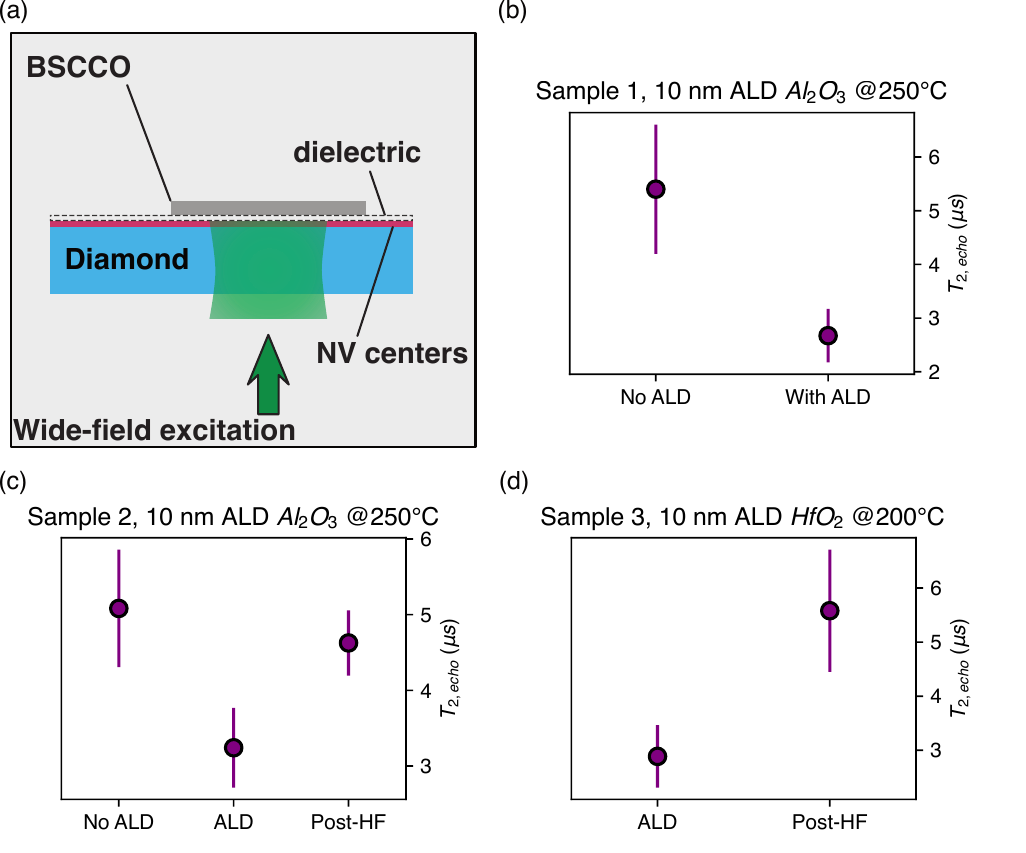}
	\caption{\textbf{Effect of dielectric spacer on the NV center $T_2$} 
    \textbf{a}, Schematics showing the configuration of the characterization experiments.
    \textbf{b}, The NV center $T_2$ measured on a 3\;keV implanted sample (sample\;1) with and without a 10\;nm of ALD Al$_2$O$_3$ deposited at 250\;C,
    \textbf{c}, The NV center $T_2$ measured on a 3\;keV implanted sample (sample\;2) with and without a 10\;nm of ALD Al$_2$O$_3$ deposited at 250\;C, and the $T_2$ after dipping the sample in hydrofluoric acid for 1 minute to remove the dielectric layer.
    \textbf{d}, The NV center $T_2$ measured on a 3\;keV implanted sample (sample\;3) with a 10\;nm of ALD HfO$_2$ deposited at 200\;C, and the $T_2$ after dipping the sample in hydrofluoric acid for 1 minute to remove the dielectric layer. This shows that the 10\;nm dielectric layer reduces the NV center $T_2$ from more than 5\;\textmu s in the absence of dielectric to less than 3\;\textmu s in the presence of the dielectric layer for both Al$_2$O$_3$ and HfO$_2$.
    }
	\label{fig:SI_dielectric_T2}
\end{figure*}

\begin{figure*}[ht]
	\centering
	\includegraphics[width=180mm]{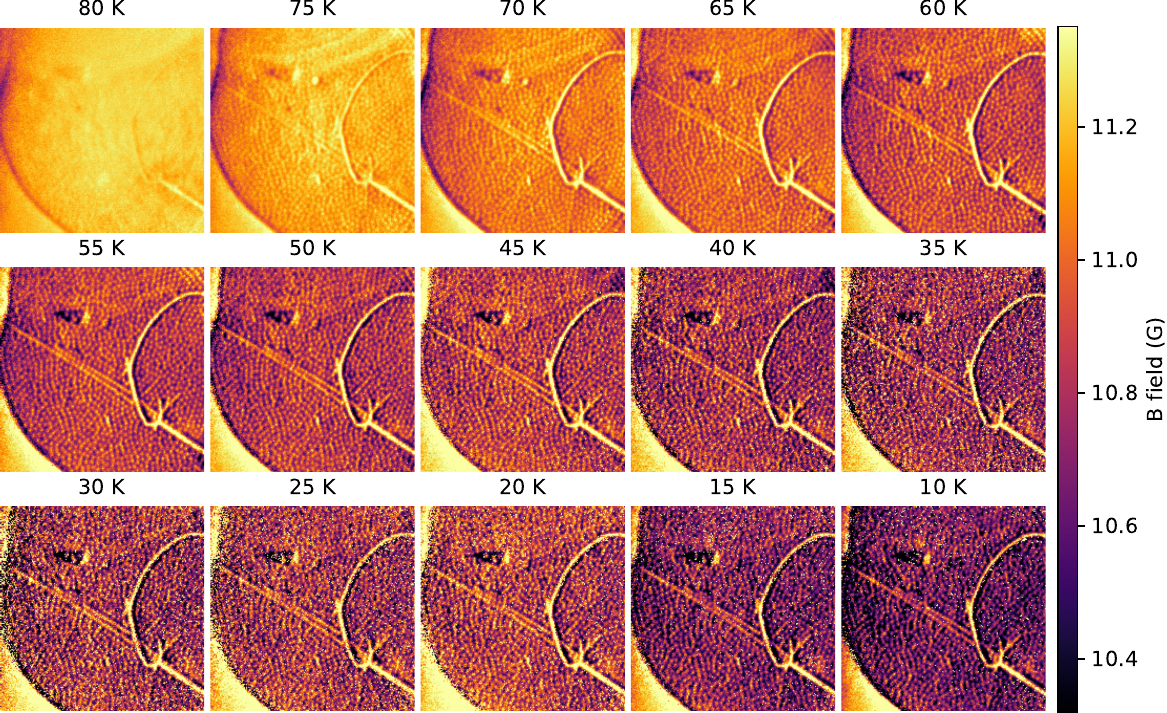}
	\caption{\textbf{Temperature dependent magnetic field map.} 
    This figure shows the static field maps taken at different temperatures from 80\;K to 10\;K with a spacing of 5\;K, FC in a 16~G field. 
    }
	\label{fig:SI_temp_dep_bfield}
\end{figure*}

\begin{figure*}[ht]
	\centering
	\includegraphics[width=180mm]{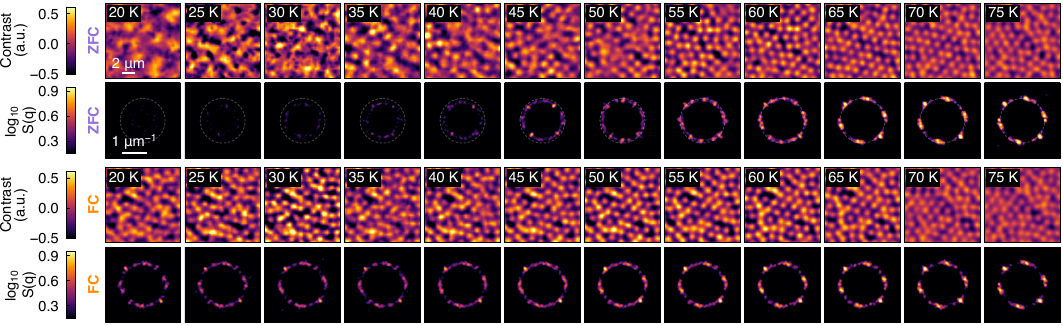}
	\caption{\textbf{Temperature-dependent structure factor under ZFC and FC.} 
    This figure shows the static field maps and the corresponding structure factor taken at different temperatures from 20\;K to 75\;K with a spacing of 5\;K under ZFC (top) or FC (bottom). 
    }
	\label{fig:SI_structure_factor_T}
\end{figure*}

\begin{figure*}[ht]
	\centering
	\includegraphics[width=65mm]{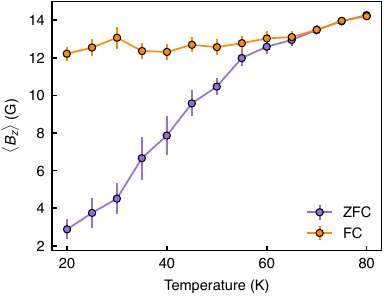}
	\caption{\textbf{Average field versus temperature under ZFC and FC.} 
    This figure shows the the change of average field over the field of view at different temperatures under ZFC or FC.
    }
	\label{fig:SI_B_T_FC_ZFC}
\end{figure*}

\begin{figure*}[ht]
	\centering
	\includegraphics[width=135mm]{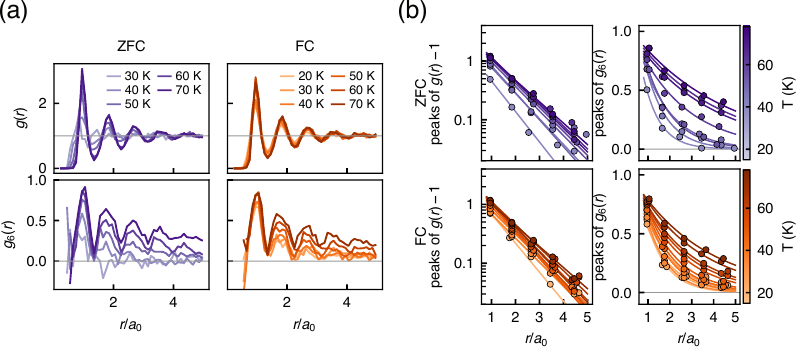}
	\caption{\textbf{Raw data of temperature dependent translational and rotational ordering under zero-field cooling (ZFC) or field-cooling (FC).}
    \textbf{a}, The raw data for the translational (top) and rotational (bottom) correlation as a function of displacement under ZFC (left) or FC (right) at selected temperatures. $a_0$ is the expected vortex lattice spacing. 
    \textbf{b}, Extracted peak positions fit to an single exponential decay $y=Ae^{-(r/\xi)}$ to extract the correlation length length of the translational correlation $\xi_T$ and the rotational correlation $\xi_6$. Top/bottom row: ZFC/FC. Left/right column: translational/rotational correlation.
    }
	\label{fig:SI_vortex_order}
\end{figure*}

\begin{figure*}[ht]
	\centering
	\includegraphics[width=130 mm]{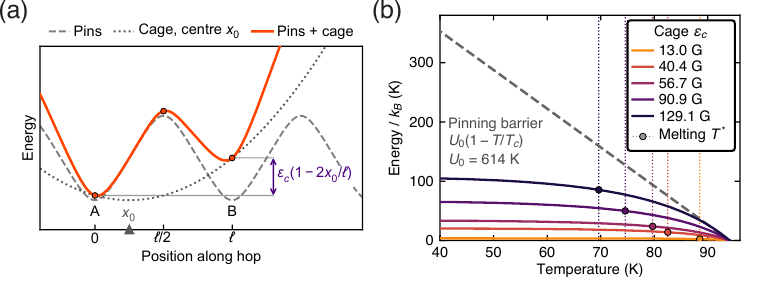}
	\caption{\textbf{Pinning and interaction energy landscape.} 
    \textbf{a}, Each vortex hops between pinning sites A and B. Interactions between vortices energetically penalize further displacements from an equilibrium position, which manifest as decreased potential well depth and increased curvature.
    \textbf{b}, Comparison between pinning and interaction cage energy as a function of temperature.
    }
	\label{fig:SI_energy_landscape}
\end{figure*}

\begin{figure*}[ht]
	\centering
	\includegraphics[width=124mm]{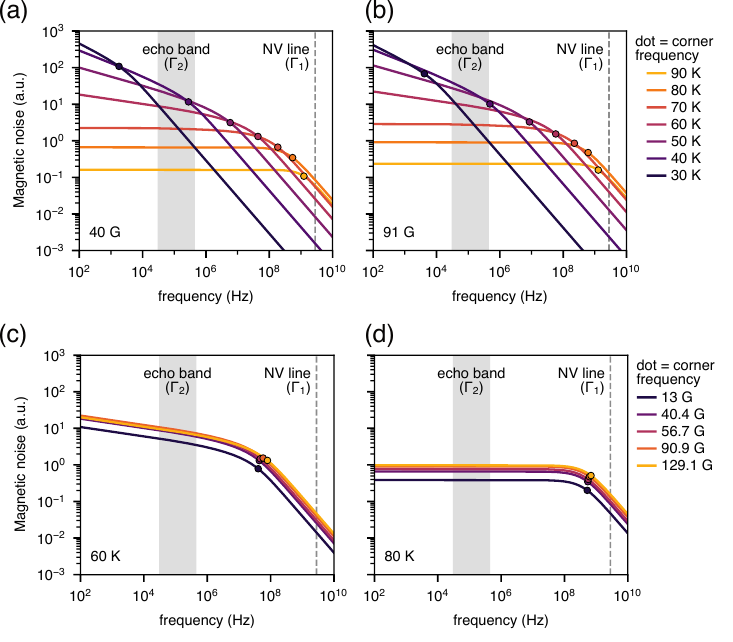}
	\caption{\textbf{Temperature and field dependent magnetic noise spectra of flux hopping.}
    \textbf{a}, \textbf{b}. Noise spectra of vortex hopping at 40~G and 91~G applied field from 30 to 90~K. At lower temperatures, the thermally activated hopping slows down, causing the corner frequency to decrease. 
    \textbf{c}, \textbf{d}. Noise spectra of vortex hopping at 60~K and 80~K, with different applied fields. At higher fields, there are more vortices.
    }
	\label{fig:SI_hop_model_spectra}
\end{figure*}

\begin{figure*}[ht]
	\centering
	\includegraphics[width=124mm]{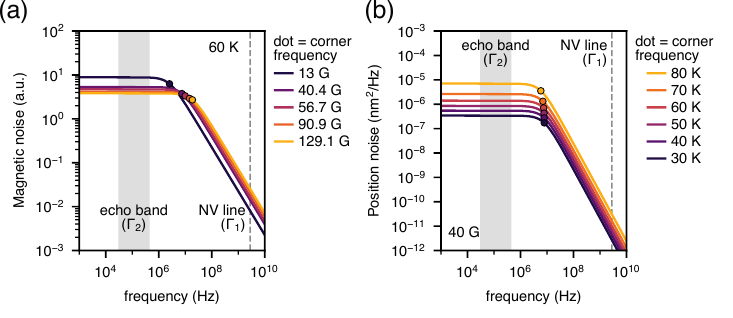}
	\caption{\textbf{Field and temperature dependent magnetic noise spectra of viscous jitter}
    \textbf{a}, Magnetic noise spectra at 60~K at different fields. As the field increases, the vortices are packed more tightly, and the spring constant increases (stiffer spring). This results in a increase in corner frequency.
    \textbf{b}, Magnetic noise spectra at 40~G at different temperatures. The spring slightly softens as temperature increases. The magnitude of the nose increases as temperature rises since thermal energy is the source of the drive.
    }
	\label{fig:SI_viscous_jitter_model_spectra}
\end{figure*}

\begin{figure*}[ht]
	\centering
	\includegraphics[width=124mm]{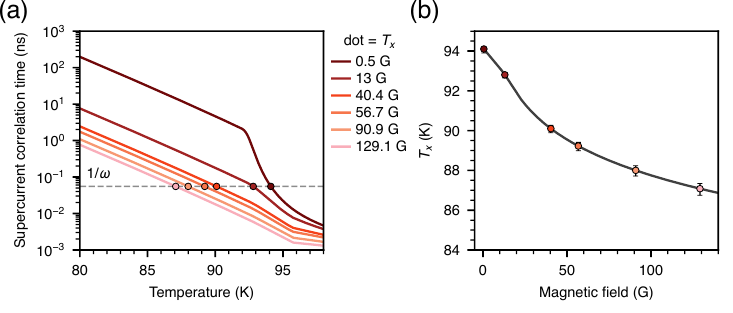}
	\caption{\textbf{Field and temperature dependence of supercurrent decay rate.}
    \textbf{a}, The supercurrent correlation time $\tau_{\text{SC}}$ versus temperature for different magnetic fields. The magnetic noise the NV center sees peaks when $\tau_{\text{SC}}$ crosses $1/\omega$ where $\omega$ is the NV center sensing frequency.
    \textbf{b}, The peak temperature $T_x$ is determined by the number of free vortices in the system. At low fields thermal vortex-anti-vortex pairs cause supercurrent decay. At higher fields, the peak temperature is determined by free field-induced vortices. The line is given by solving equation~\cref{eq:sc_normalized_rate} for $y=1$.
    }
	\label{fig:SI_supercurrent_fluctuations_rate_theory}
\end{figure*}

\begin{figure*}[ht]
	\centering
	\includegraphics[width=131mm]{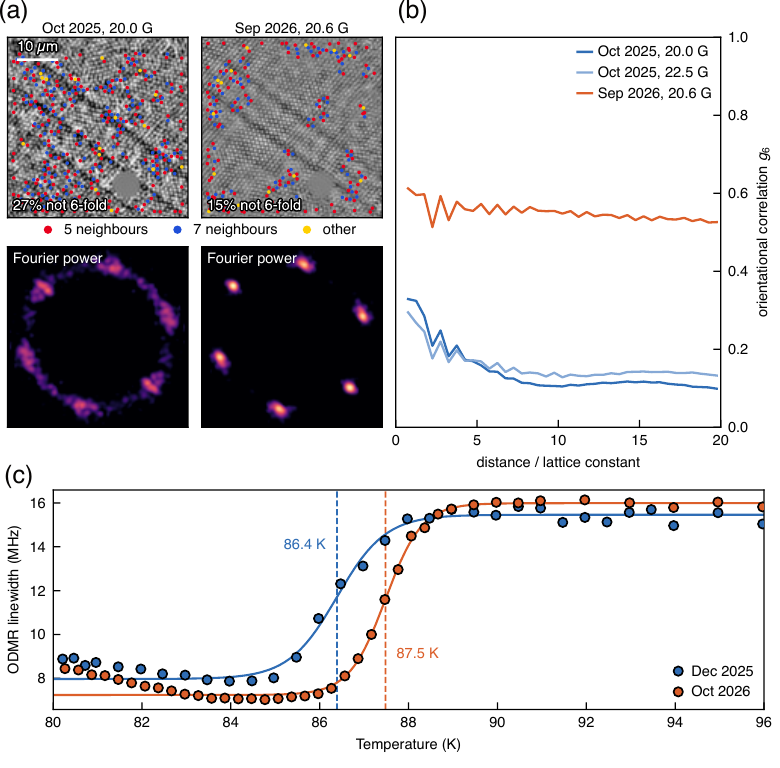}
	\caption{\textbf{Change of sample properties measured 10 months apart.}
    The same sample was taken out of the cryostat and being stored in liquid nitrogen for 7 months before the new measurement was taken in September, 2026.
    \textbf{a}, (top row) Vortex image of the same sample and same region, taken 11 months apart. The uncolored vortices have 6 nearest neighbors, and the defects are color-coded based on the number of nearest neighbors. The density of defect decreased significantly from 27\% to 15\%, and the spatial distribution also changes. (bottom row) The Fourier transform of the two vortex position maps. The Fourier transform is taken on the position of the vortices. The power at the six Bragg peaks is significantly stronger in September, 2026. 
    \textbf{b}, The orientational correlation $g_6$ taken on the images. The ones taken in October, 2025 show a low orientational order that decays in five lattice sites across the image, indicating that there are multiple domains across the image. The one taken in September, 2026 shows 3x higher value that barely decays, indicating that the ordering is long-ranged.
    \textbf{c}, The ODMR linewidth taken at zero applied field. The mid-point of the transition is taken to be the $T_c$. $T_c$ increased by 1.1~K between December, 2025 and October, 2026.
    }
	\label{fig:SI_sample_change}
\end{figure*}

\begin{figure*}[ht]
	\centering
	\includegraphics[width=136mm]{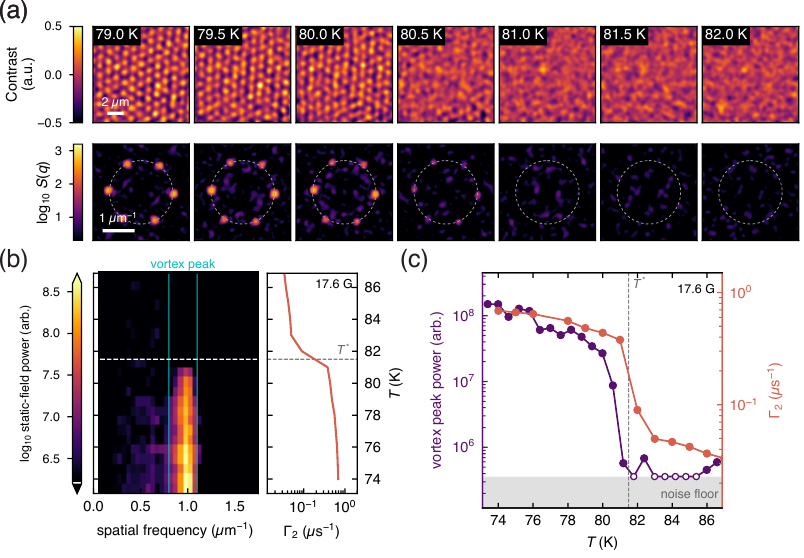}
	\caption{\textbf{Static field and noise signatures of vortex lattice melting.}
    \textbf{a}, Static field maps and corresponding structure factor maps taken FC in a $\sim$18~G field. 
    \textbf{b}, Heatmap showing the radially averaged static-field power versus spatial frequency taken at different temperatures, and the corresponding $\Gamma_2$ at each temperature. The static field measurements were taken in one temperature sweep, and the $\Gamma_2$ was taken in a subsequent temperature sweep.
    \textbf{c}, The change in vortex peak power overlaid on $\Gamma_2$ in a range near $T^*$.
    }
	\label{fig:SI_static_melting_signature}
\end{figure*}

\begin{figure}[ht]
	\centering
	\includegraphics[width=120mm]{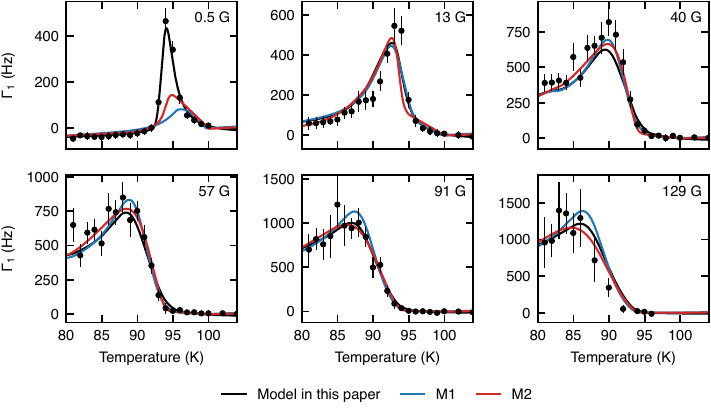}
	\caption{\textbf{Fits without the free-vortex term.} $\Gamma_1$ at six fields (dots) with the joint fits of this work
	(black) and of M1 and M2 (\cref{eq:sc_rate_noBKT}). At 0.5~G, the residual field of the lowest sweep, M1 and M2 give a
	peak 3--6 times too low and 1--2~K too high.}
	\label{fig:SI_no_BKT}
\end{figure}

\end{document}